# Repeater Jamming Discrimination in the Instantaneous Correlation Domain via Relative Doppler Spectrum

**XINAN ZHENG**

**CHUN LI**

**JIAMENG PAN**

**QINGLONG BAO**

**WEIDONG HU**

National University of Defense Technology, Changsha, China

***Abstract*—Repeater jamming generates coherent false-target echoes that closely resemble true-target echoes after matched filtering, making reliable discrimination challenging. The relative motion among scattering centers of a true target induces distinct Doppler components that are generally absent in fixed-template repeater jamming. We characterize this structural difference using the relative Doppler spectrum (RDS), which describes the scattering centers' relative Doppler frequencies and their associated energy distribution. An instantaneous correlation kernel (ICK), defined as the integrand of the matched-filter integral, is further introduced to preserve the fast-time structure of the received signal. By constructing an instantaneous correlation matrix (ICM) in the instantaneous correlation domain (ICD), the relationship between the number of distinct RDS spectral lines and the matrix rank is established under appropriate identifiability conditions, enabling jamming discrimination through a matrix-rank test. Based on this criterion, this article proposes the atomic-norm-assisted relative micro-motion discrimination (AN-RMD) algorithm. The algorithm incorporates range–Doppler migration compensation and ICD-based range windowing to mitigate bulk-motion effects and overlapping echoes, respectively. Continuous-domain atomic norm regularization is employed to jointly estimate the fixed fast-time pattern and the relative micro-motion components. Finally, a rank-one model adequacy test yields one of three decisions: true target, repeater jamming, or inconclusive. Simulation results demonstrate that the proposed algorithm enables accurate jamming discrimination and outperforms the comparison methods in both single-source and mixed-source scenarios.**

Manuscript received XXXXX 00, 0000; revised XXXXX 00, 0000; accepted XXXXX 00, 0000.

This work was supported by the National Natural Science Foundation of China under Grant 62201594

Authors’ addresses: Xinan Zheng, Chun Li, Jiameng Pan, Qinglong Bao, and Weidong Hu are with the National Key Laboratory of Science and Technology on Automatic Target Recognition, College of Electronic Science and Technology, National University of Defense Technology, Changsha 410073, China, E-mail: (zhengxinan_nudt@nudt.edu.cn; lichun_nudt@nudt.edu.cn; panjiameng@nudt.edu.cn; baoqinglong@nudt.edu.cn; wdhu@nudt.edu.cn) (*Corresponding author: Qinglong Bao; Jiameng Pan*).

## I. INTRODUCTION

Digital radio frequency memory (DRFM) jammers intercept, store, and coherently retransmit radar signals. By applying additional delay, Doppler shift, and complex amplitude modulation, they generate false targets that closely resemble true target echoes [1], [2]. Because repeater jamming is coherent with the radar waveform, it benefits from the same pulse-compression gain. At very low transmit power, a jammer can therefore generate high-intensity false targets in the range profile that are structurally similar to true targets. Therefore, full-pulse repeater jamming has long been considered one of the most threatening jamming types in radar countermeasures [3]. Advances in digital channelized receivers and high-speed memory devices have enabled modern DRFM jammers to adjust the retransmission delay and Doppler shift independently on a pulse-to-pulse basis. Such jammers can generate dense false-target groups in the range–Doppler plane [4], simulate motion trajectories with constant velocity, time-varying velocity, or even acceleration [5], and achieve finer-grained jamming control and more realistic deception effects via joint space–time–frequency modulation [6]. Discriminating and countering repeater jamming remain one of the most challenging problems in the radar field.

Repeater jamming discrimination has been studied extensively, and the reported methods fall into three technical approaches. The first approach exploits the additional spatial degrees of freedom provided by networked multi-station observation to counter jamming. Because the stations have different observation geometries, the same false target is observed differently by different stations, whereas a true target is observed consistently. Prior work has exploited the inconsistency of the estimated velocity across stations to discriminate jamming [7], [8]. Building on this, other studies have introduced gridless super-resolution methods to improve plot estimation accuracy [9], [10] and combined them with a probability hypothesis density (PHD) filter to suppress track contamination caused by false targets at multiple ranges [11]. However, these methods require multiple spatially separated stations, and their effectiveness depends on sufficient geometric diversity among stations. These methods are inapplicable to single-station systems and rely heavily on a reliable data link for multi-station coordination.

The second approach extracts the feature carried by the received signal to discriminate jamming. Prior work has used time–frequency analysis methods, such as the Fourier transform, the short-time Fourier transform and the wavelet transform, to extract jamming features from the echoes and identify for a specific type of jamming [12], [13], [14]. However, these methods are highly vulnerable to variations in jamming modes or parameters, leading to severe performance degradation. Another line of work exploits targets micro-motion features to discriminate jamming. The micro-Doppler modulation model of a target establishes the physical basis for micro-motion analysis [15]. Based on this foundation, micro-motion features have been extracted to discriminate a towed radar active decoy (TRAD) within the long-range mainlobe [16]. The degradation patterns of micro-Doppler features under different jamming types have also been analyzed, providing a basis for discriminating various jamming types. [17]. However, a narrowband radar does not resolve scattering centers in the range profile, so scattering features cannot be extracted reliably. To overcome the limitations of hand-crafted features, researchers have recently turned to data-driven deep learning methods for jamming recognition. Specifically, multi-domain feature fusion via dual-branch networks and semantic graph reasoning have been proposed to improve accuracy under low JNR conditions [18], [19]. Additionally, contrastive learning enhances model generalization when labeled data is limited [20]. These methods achieve high accuracy on specific datasets; however, supervised training relies on large labeled datasets, and the decision process lacks interpretability, which limits their applicability to closed-loop anti-jamming decision making.

The third approach introduces transmit degrees of freedom to increase the difference between jamming and the target. Prior work has applied a joint transmit–receive design to frequency diverse array (FDA) radar, thereby separating deceptive jamming from the target in the range–angle plane [21]. Other work has combined frequency-agile waveforms with sparse recovery, enabling effective identification and suppression of interrupted sampling repeater jamming (ISRJ) [22]. Hash functions and game theory have also been introduced into waveform design to enhance the adaptivity of radar waveforms, making it difficult for jammers to replicate and retransmit the radar signal [23], [24]. Overall, this approach improves target–jamming separability, but it requires transmit-side cooperation and prior or online knowledge of the jamming type and its parameters.

These approaches therefore rely on transform-domain features or labeled data, or on transmit-side degrees of freedom, and none of them provides a structural criterion grounded in the physical mechanism and independent of the training scenario. We base our analysis on the fact that a true target comprises multiple scattering centers, and the relative micro-motion among these centers generates relative Doppler components in the echo [25], [26]. Because a jammer cannot determine the target's scattering characteristics from the radar's perspective, it cannot replicate the target's relative Doppler structure. Consequently, we define the relative Doppler components of the scattering centers and their energy distribution as the relative Doppler spectrum (RDS). However, matched filtering integrates out the fast-time dimension, causing the spectral lines to lose their correspondence with specific scattering centers[27], [28], [29]. To preserve this intra-pulse structure, we define the matched-filter integrand as the instantaneous correlation kernel (ICK) and construct the instantaneous correlation domain (ICD). The ICD serves as an intermediate representation in the integrate-then-detect chain. Based on the ICD, we propose the atomic-norm-assisted relative micro-motion discrimination (AN-RMD) algorithm to accurately estimate the relative micro-motion and discriminate jamming.

The main contributions of this paper are as follows.

1) We propose the RDS and the ICK. The RDS characterizes the relative Doppler component of each scattering center and its energy distribution. The ICK maps the echo to a slow-fast time domain, transforming relative delays into fast-time frequencies to enable super-resolution delay estimation and precise scattering attribution under overlapping echoes.
2) We establish the rank structure of the ICD and derive the corresponding identifiability boundary. Then; the range window is extended to the ICD to suppress other range-cell signals while preserving the fast-time structure of the target range cell.
3) We propose the AN-RMD algorithm, it compensates for the range–Doppler migration,

estimates the relative scattering components with a continuous atomic norm to avoid grid mismatch, and removes in-window overlapping components by a target-size prior before the rank-one sufficiency test.

The rest of this article is organized as follows. Section II establishes the signal model. Section III defines the RDS and the ICK, establishes the rank structure in the ICD, and derives the identifiability boundary. Section IV presents the AN-RMD algorithm and its implementation. Section V validates the proposed method through simulations.

# II. SIGNAL MODEL AND PROBLEM FORMULATION

## A. Radar Transmit Signal Model

The received signal within a coherent processing interval (CPI) is described in terms of fast-time $t \in T_{\mathrm{f}}$ and slow-time $\eta \in T_{\mathrm{s}}$. The slow-time sampling instants are $\eta_m = mT_{\mathrm{r}}, m = 0, \ldots, \mathrm{M} - 1$, where $T_{\mathrm{r}}$ is the pulse repetition interval (PRI). The radar is assumed to transmit a narrowband linear frequency modulation (LFM) signal. Its baseband complex envelope has pulse width of $T_{\mathrm{p}}$, bandwidth $B$, and amplitude $A_{\mathrm{x}}$; the chirp rate is $K = B/T_{\mathrm{p}}$. With the pulse center as the phase reference, the baseband LFM signal is given by

$$x(t) = A_{\mathrm{x}} \mathrm{rect}\left(\frac{t - T_{\mathrm{p}}/2}{T_{\mathrm{p}}}\right) \mathrm{e}^{\mathrm{j}\pi K \left(t - T_{\mathrm{p}}/2\right)^2} \tag{1}$$

where $\mathrm{rect}(x) = 1, (|x| \leq 1/2)$ denotes the rectangular function. The delay–Doppler operator on the fast-time variable and its inverse are defined as follows.

$$\begin{gathered} (\mathcal{U}_{\tau, f_{\mathrm{D}}} b)(t) = \mathrm{e}^{\mathrm{j}2\pi f_{\mathrm{D}} t} b(t - \tau) \\ (\mathcal{R}_{\tau, f_{\mathrm{D}}} y)(t) = \mathrm{e}^{-\mathrm{j}2\pi f_{\mathrm{D}} (t + \tau)} y(t + \tau) \end{gathered} \tag{2}$$

## B. Repeater Jamming Signal Model

The jammer is assumed to intercept the radar signal without distortion and apply a target-signature modulation by convolving the intercepted pulse with a preset template, thereby forming the retransmission template. Suppose that the jammer generates $Q_{\mathrm{J}}$ false targets in total. For the $i$-th false target, its retransmission template is

$$c_i^{\mathrm{J}}(t) = (h_i^{\mathrm{J}} * x)(t) = \int_{-\infty}^{+\infty} h_i^{\mathrm{J}}(\xi) x(t - \xi) \, \mathrm{d}\xi \tag{3}$$

When the jammer does not modulate the target signature, $h_i^{\mathrm{J}}(t)$ is set to $\delta(t)$, so $c_i^{\mathrm{J}}(t) = x(t)$; this is point-target repeater jamming. Then, the jammer adjusts the delay–Doppler of the signal to produce a more effective jamming effect. The delay–Doppler vector of the $i$-th false target is $\boldsymbol{d}_i^{\mathrm{J}}(\eta) = [\tau_i^{\mathrm{J}}(\eta), 2v_i^{\mathrm{J}}(\eta)/\lambda]^{\mathrm{T}}$, where $\tau_i^{\mathrm{J}}(\eta)$ and $v_i^{\mathrm{J}}(\eta)$ are the delay and velocity, $\lambda$ is the carrier wavelength. The $i$-th false target is

$$j_i(\eta, t) = \kappa_i^{\mathrm{J}}(\eta) (\mathcal{U}_{\boldsymbol{d}_i^{\mathrm{J}}(\eta)} c_i^{\mathrm{J}})(t) \tag{4}$$

In (4), $d_i^{\mathrm{J}}(\eta)$ varies continuously with slow-time, so a false target can emulate variable velocity and range walk. The term $\kappa_i^{\mathrm{J}}(\eta)$ collects the interception-link gain, amplitude modulation, initial phase, Doppler phase, and other factors. Finally, the repeater jamming model can be written as

$$j(\eta, t) = \sum_{i=1}^{Q_{\mathrm{J}}} j_i(\eta, t) = \sum_{i=1}^{Q_{\mathrm{J}}} \kappa_i^{\mathrm{J}}(\eta) (\mathcal{U}_{\boldsymbol{d}_i^{\mathrm{J}}(\eta)} c_i^{\mathrm{J}})(t) \tag{5}$$

It can be observed that although a jammer can vary the bulk delay and Doppler on a pulse-to-pulse basis, the relative delays and velocities among the scattering centers are fixed by the template and remain constant within the CPI. This is the standard model for a repeater jammer that modulates a stored copy of the intercepted pulse.

## C. Target Relative Micro-Motion Model

This section first defines two terms. The motion common to all scattering is the bulk translational motion, which corresponds to the center-of-mass translation of the target. The motion of a scattering center relative to reference scattering center (RSC) is the relative micro-motion, which is induced by the target's rotation, vibration, or nonrigid deformation.

A true target has a physical size. Although a narrowband radar cannot resolve this extent in the range profile, the echo still carries the target signature. Therefore, this paper adopts a multiple-scattering-center model to describe a true target. It should be noted that the model captures the echo-structure difference between an extended target and a point target without requiring precise scattering modeling.

Suppose that a target comprises $P$ scattering centers. Under the narrowband assumption, its baseband echo is

$$r_{\mathrm{T}}(\eta, t) = \sum_{p=1}^{P} \alpha_p(\eta) x\left(t - \tau_p(\eta)\right) e^{\mathrm{j}[\chi_p(\eta) + 2\pi f_{\mathrm{D},p}(\eta) t]} \tag{6}$$

where $\alpha_p(\eta)$ is the complex scattering coefficient, $\tau_p(\eta)$ is the delay of the $p$-th scattering center, and $\chi_p(\eta)$ is the Doppler phase accumulated over slow time.

At slow-time positions where the total target scattering energy is nonzero, the energy weights are defined as

$$\rho_p(\eta) = \frac{|\alpha_p(\eta)|^2}{\sum_{\ell=1}^{P} |\alpha_\ell(\eta)|^2} \quad \sum_{p=1}^{P} \rho_p(\eta) = 1 \tag{7}$$

The energy-weighted centroid of the target scattering energy is taken as the RSC. Then the delay and radial velocity of the RSC are expressed as

$$\tau_{\mathrm{c}}(\eta) = \sum_{p=1}^{P} \rho_p(\eta) \tau_p(\eta) \quad v_{\mathrm{c}}(\eta) = \sum_{p=1}^{P} \rho_p(\eta) v_p(\eta) \tag{8}$$

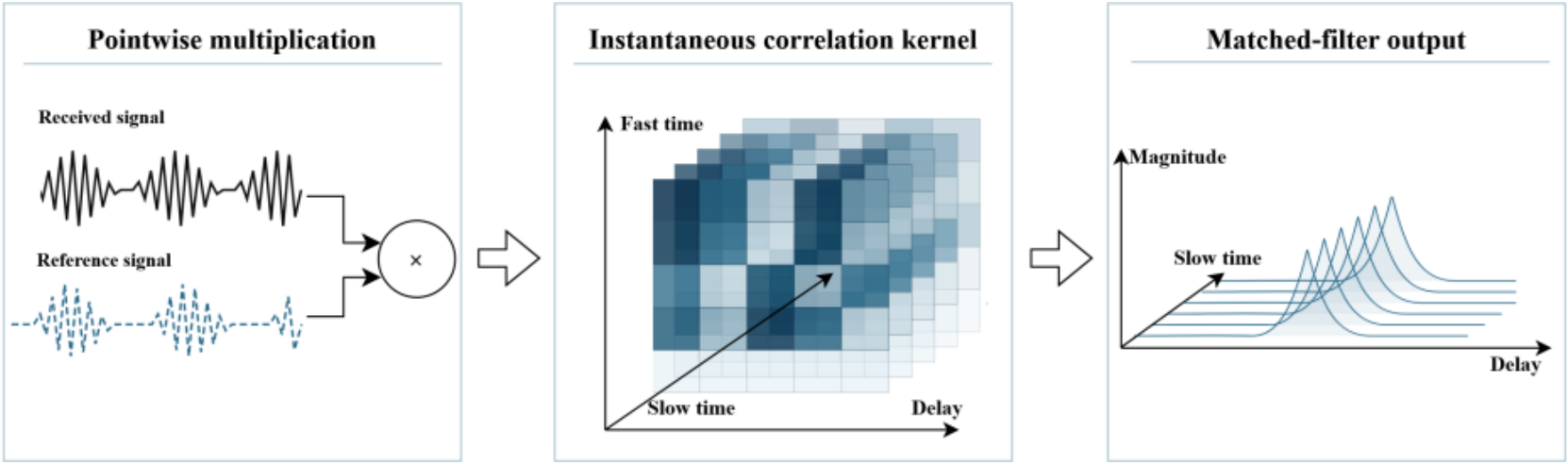

Fig. 1. Relationship between the ICK and matched filtering

The motion of the $p$-th scattering center is decomposed into bulk translational motion and the motion relative to the RSC, with relative delay $\Delta\tau_p(\eta) = \tau_p(\eta) - \tau_c(\eta)$ and relative radial velocity $\Delta\nu_p(\eta) = \nu_p(\eta) - \nu_c(\eta)$. Let $\theta_{\mathrm{c}}(\eta) = (\tau_{\mathrm{c}}(\eta), \nu_{\mathrm{c}}(\eta))$ be the RSC motion and $\Delta\theta_p(\eta) = (\Delta\tau_p(\eta), \Delta\nu_p(\eta))$ denote the relative micro-motion of the $p$-th scattering center.

Each scattering center therefore has a distinct relative delay and radial velocity, and both vary with the target motion and attitude within the CPI. The relative Doppler shift is proportional to the relative radial velocity, so this structure appears in the echo as distinct Doppler components.

# III. RDS AND ICD CHARACTERIZATION

Section II showed that the relative micro-motion of the scattering centers produces relative Doppler components. This section defines the RDS to characterize them. Conventional processing compresses the fast-time structure, obscuring the attribution of spectral lines to scattering centers. We thus define the ICK to introduce the ICD, which preserves this structure to enable accurate attribution and enhance target-jamming discrimination.

## A. Relative Doppler Spectrum

Let the Doppler frequency of the RSD be $f_{\mathrm{D,c}}$, and let that of the $p$ -th scattering center be $f_{\mathrm{D},p}$ .Its relative Doppler is $\Delta f_{\mathrm{D},p} = f_{\mathrm{D},p} - f_{\mathrm{D},c}$. The line spectrum formed by the relative Doppler values and their energies defined as the RDS:

$$S_f(\Delta f_{\mathrm{D}}) = \sum_{p=1}^{P} |a_p|^2 \delta(\Delta f_{\mathrm{D}} - \Delta f_{\mathrm{D},p}) \tag{9}$$

where $\delta(\cdot)$ is the Dirac delta function, $\Delta f_{\mathrm{D}}$ is the relative Doppler axis variable. The number of spectral lines is defined as the number of distinct relative Doppler values and is denoted by $N_{\mathrm{f}}$.

For a true target, the relative Doppler frequencies are generally distinct, so the RDS exhibits multiple spectral lines. A repeater jammer can use taps to emulate a multi-scattering-center target, but all scattering centers share the same Doppler, so the RDS degenerates to a single spectral line.

However, the RDS is not directly observable in conventional processing. Pulse compression reduces the fast-time dimension to a complex scalar, and the slow-time Fourier transform is limited by the Doppler resolution cell. When the Doppler spacing between scattering centers is below one cell, the spectrum shows a single peak and the number of spectral lines cannot be counted. Moreover, the result provides only the positions and strengths of the Doppler components and cannot attribute them to individual scattering centers.

## B. Instantaneous Correlation Kernel

The radar's noise-free received signal and the matched-filter output are given by

$$\begin{aligned} r^{(0)}(\eta, t) &= r_{\mathrm{T}}(\eta, t) + j(\eta, t) \\ z^{(0)}(\eta, \tau) &= \int_{T_{\mathrm{f}}} r^{(0)}(\eta, t) x^*(t - \tau)\, dt \end{aligned} \tag{10}$$

where $r_{\mathrm{T}}$ is the true-target echo; $j(\eta, t)$ is the jamming signal; $\tau$ denotes the reference delay; $(\cdot)^*$ denotes complex conjugation; and $T_{\mathrm{f}}$ is the effective signal-overlap region.

Define the integrand of the matched-filter integral as the ICK

$$C(\eta; \tau, t) = r^{(0)}(\eta, t) x^*(t - \tau) \tag{11}$$

with $C_\tau(\eta, t) \equiv C(\eta; \tau, t)$ . For a fixed $\eta$ , $C_\tau(\eta, t)$ that describes the fast-time structure within one pulse and is called a fast-time slice. As $\eta$ varies, $C_\tau(\eta, t)$ forms a family of slices, one per pulse.

It should be noted that the ICK does not introduce any additional physical information. Its primary function is to map the relative delay to fast-time frequency, thereby facilitating the subsequent discrimination algorithm. Integrating the ICK along fast-time yields the matched-filter output. Fig. 1 illustrates the relation among the received signal, the ICK, and the matched-filter output.

Substituting the echo of the $p$-th scattering center into (11) yields

$$\begin{aligned} C_{p,\tau}(\eta, t) &= a_p(\eta, \tau) w_p(\eta, \tau, t) e^{\mathrm{j}2\pi f_p(\eta, \tau) t} \\ &= a_p(\eta, \tau) b_{p,\tau}(\eta, t) \end{aligned} \tag{12}$$

where $a_p(\eta,\tau) = \alpha_p(\eta)e^{\{\mathrm{j}[\chi_p(\eta)+\phi_p(\eta,\tau)]\}}$ is the slow-time coefficient, $w_p(\eta,\tau,t)$ is the overlap envelope, and $f_p(\eta,\tau) = f_{\mathrm{D},p}(\eta) + K[\tau - \tau_p(\eta)]$ represents the fast-time frequency. The term $b_{p,\tau}(\eta,t)$ is the fast-time pattern. Since the signal envelope and relative Doppler remain nearly invariant within the CPI, $b_{p,\tau}(\eta,t)$ can be further approximated as $b_{p,\tau}(t)$.

To isolate the relative Doppler, we first remove the motion common to all scattering centers. For the echo of a candidate track, $\hat{\theta}_{\mathrm{c}}(\eta) = (\hat{\tau}_{\mathrm{c}}(\eta), \hat{v}_{\mathrm{c}}(\eta))$ is estimated and the inverse transform is applied to the received echo.

When the trajectory is estimated accurately, the fast-time frequency becomes $\tilde{f}_p(\eta,\tau) = \Delta f_{\mathrm{D},p} + K(\tau - \delta\tau_p(\eta))$, where the first term is the relative Doppler frequency and the second set by the relative delay. Motion compensation therefore leaves only the pulse-to-pulse variation caused by the relative micro-motion, and each fast-time pattern carries the relative Doppler information.

## C. ICD-Based Discrimination Criterion

To measure how independently the fast-time patterns evolve, this section defines the fast-time subspace in the continuous domain through the Hilbert–Schmidt operator and its adjoint, and shows that this subspace coincides with the row space of the ICM.

The Hilbert–Schmidt operator and its adjoint are defined as follows:

$$
\begin{gathered}
(K_{\tilde{C}_\tau} f)(\eta) = \left\langle \tilde{C}_\tau(\eta,\cdot), f \right\rangle_{H_{\mathrm{f}}} = \int_{T_{\mathrm{f}}} \tilde{C}_\tau^*(\eta,t) f(t)\, dt \\
\tilde{S}_\tau = \overline{\mathrm{Ran}(K_{\tilde{C}_\tau}^*)} = \overline{\mathrm{span}\{\tilde{C}_\tau(\eta,\cdot): \eta \in T_{\mathrm{s}}\}} \subseteq H_{\mathrm{f}}
\end{gathered} \tag{13}
$$

where $H_{\mathrm{f}}$ and $H_{\mathrm{s}}$ are the square-integrable function spaces of fast-time and slow-time; the overbar denotes closure, $f$ is a test function, $\mathcal{K}_{\tilde{C}_\tau}$ is the Hilbert–Schmidt operator with kernel $\tilde{C}_\tau$; and $Ran(\cdot)$ denotes the range, $\tilde{S}_\tau$ is the fast-time subspace; with dimension $dim\tilde{S}_\tau$.

From (12), the ICK after compensating for the RSC motion is

$$
\tilde{C}_\tau(\eta,t) = \sum_{p=1}^{P} \tilde{a}_p(\eta,\tau)\tilde{b}_{p,\tau}(t) \tag{14}
$$

For each $\eta$, the kernel is a linear combination of $\tilde{b}_{p,\tau}$. If the coefficients $\tilde{a}_p$ are linearly independent, $S_\tau = \mathrm{span}\{\tilde{b}_{p,\tau}\}$. When the functions $\tilde{b}_{p,\tau}$ are also linearly independent, $\mathrm{dim}\tilde{S}_\tau = P$.

Each spectral line in the RDS corresponds to a slow-time phase $e^{\mathrm{j}2\pi\Delta f_{\mathrm{D},p}\eta}$. When the spectral lines and the fast-time patterns correspond one to one, $N_f = P$. Therefore, $\mathrm{dim}\tilde{S}_\tau = N_f = P$.

By sampling (14) with slow time as rows and fast-time as columns, we obtain

$$
\boldsymbol{Z} = \sum_{p=1}^{P} a_p\, \boldsymbol{\psi}_p \boldsymbol{b}_{p,\tau}^T \tag{15}
$$

where $\boldsymbol{Z} \in C^{M \times N}$ is the ICM, $\boldsymbol{\psi}_p$ is the slow-time phase vector. Therefore, the row space of $Z$ is the finite-sample realization of $\tilde{S}_\tau$. When $N$ is sufficiently large, $\mathrm{rank}(\boldsymbol{Z}) = \mathrm{dim}\tilde{S}_\tau$. Hence, $\mathrm{dim}\tilde{S}_\tau = N_f = \mathrm{rank}(\boldsymbol{Z})$, which indicates that the subspace dimension, the number of spectral lines, and the row rank are equal.

We next analyze the difference in subspace dimension between jamming and the target. For the $i$-th false target produced by repeater jamming, after motion compensation, the ICK is

$$
\tilde{C}_{J,i,\tau}(\eta,t) = \tilde{\kappa}_i^J(\eta)\tilde{c}_i^J(t)x^*(t-\tau) = \tilde{\kappa}_i^J(\eta)\tilde{b}_{J,i,\tau}(t) \tag{16}
$$

where $\tilde{b}_{J,i,\tau}(t)$ is a fixed fast-time pattern. (16) shows that any two cross-sections differ only by a complex scalar $\tilde{\kappa}_i^J(\eta_1)/\tilde{\kappa}_i^J(\eta_2)$, they do not span a new fast-time direction and the subspace dimension is one:

$$
\tilde{\mathcal{S}}_{\mathrm{J},i,\tau} = \mathrm{span}\{\tilde{b}_{J,i,\tau}\} \quad \mathrm{dim}\tilde{S}_{\mathrm{J},i,\tau} = 1 \tag{17}
$$

For point-target and fixed-template repeater jamming, both modify only $\kappa$ and $b$ in (16) and leave the rank-one structure unchanged. Even when the fixed template contains multiple taps, the dimension remains one.

Unlike the jamming signal, the ICK, after motion compensation, of a true target can be expressed as a superposition of $P$ patterns:

$$
\tilde{C}_{\mathrm{T},\tau}(\eta,t) = \sum_{p=1}^{P} \tilde{a}_p(\eta,\tau)\tilde{b}_{p,\tau}(t) \tag{18}
$$

where $\tilde{b}_{p,\tau}(\eta,t)$ is the compensated pattern. For a true target, the relative delays, relative Doppler shifts, and complex coefficient of scattering centers vary independently. When at least two patterns are linearly independent, the subspace dimension is at least two:

$$
\tilde{S}_{\mathrm{T},\tau} = \mathrm{span}\{\tilde{b}_{p,\tau}\} \quad \mathrm{dim}\tilde{S}_{\mathrm{T},\tau} \geq 2 \tag{19}
$$

If the target degenerates into a point target, or if the scattering components maintain a fixed relationship with one another, then (18) reduces to the single-mode case of (16), and the subspace dimension becomes one. We now formulate the jamming discrimination criterion of this paper.

**Criterion 1 (Discrimination in the ICD):** A repeater jammer reproduces one fast-time pattern, so its relative Doppler spectrum contains a single line and the ICM is rank one. A true target comprises at least two resolvable scattering centers. When their complex scattering coefficients evolve independently, the target at least two spectral lines and an ICM of rank two or higher.

Therefore, the echo is declared as repeater jamming if the ICM has rank one, and as a true target if its rank exceeds one.

### D. ICD Discrimination Boundary

The ICD does not alter the resolution set by the bandwidth. The difference between the target and the jamming is reflected in the row rank of the ICM. When the second singular value of the matrix exceeds the noise floor, two scattering centers can be resolved.

Consider two scattering centers of equal energy. The ICM reduces to a sum of two rank-one outer products, whose singular values are determined by the eigenvalues of the slow-time and fast-time correlation matrices $G_a$ and $G_b$. Because a product of positive semidefinite matrices satisfies $\lambda_{\min}(G_a)\lambda_i(G_b) \leq \lambda_i(G_a G_b) \leq \lambda_{\max}(G_a)\lambda_i(G_b)$, taking square roots gives the corresponding bounds on the singular values. For equal energies the two bounds coincide when the two inner products are in phase. With $\rho_a$ and $\rho_b$ the moduli of the normalized inter-pulse and fast-time inner products and $g_a$ and $g_b$ the two energies, the second singular value is

$$\sigma_2 = \sqrt{g_a g_b}\sqrt{(1-\rho_a)(1-\rho_b)} \tag{20}$$

Any other phase relation between the two inner products gives a larger second singular value. By the Marchenko–Pastur law, the largest singular value of the noise matrix concentrates around $\sigma_{\mathrm{w}}(\sqrt{\mathrm{M}} + \sqrt{\mathrm{N}})$. Define the effective signal-to-noise ratio (SNR) as $\mathcal{E} = g_a g_b/[\sigma_{\mathrm{w}}^2(\sqrt{M} + \sqrt{\mathrm{N}})^2]$. From (20), the second singular direction is detectable if

$$(1-\rho_a)(1-\rho_b) \geq \frac{1}{\mathcal{E}} \tag{21}$$

The right-hand side of (21) provides a unit margin. For an LFM signal with a rectangular envelope, $\rho_b = |\mathrm{sinc}(B\Delta\tau - T_p\Delta f)|$ and $\rho_a = |\mathrm{sinc}(\mathrm{CPI} \cdot \Delta f)|$. Here $\Delta\tau = 2\Delta R/c$ is the delay difference, $\Delta R$ is the range difference between the centers, and $\Delta f$ is the relative Doppler difference. The two terms in $\rho_b$ arise from the delay mismatch and the relative Doppler, respectively. When $B\Delta\tau = T_p\Delta f$, $\rho_b = 1$; the two patterns then coincide completely and cannot be distinguished at any SNR.

Setting (21) to equality gives the detection boundary. When the relative Doppler spans more than one Doppler resolution cell over the CPI, $\rho_a$ is negligible, and the boundary reduces to the minimum normalized spacing:

$$s_{\min} \approx \frac{\sqrt{6}}{\pi}\left(\frac{1}{\mathcal{E}}\right)^{1/2} \tag{22}$$

Here, $s = l/\Delta_R$ is the spacing normalized by the range resolution cell. When the relative Doppler is below one cell, the factor $1 - \rho_a$ of (21) is below one, and the minimum detectable spacing increases; that is,

$$l_{\min}(\Delta f) = \frac{c}{2B} \cdot \frac{\sqrt{6}}{\pi}\left(\frac{1}{\mathcal{E}}\right)^{1/2}(1 - |\mathrm{sinc}(\mathrm{CPI} \cdot \Delta f)|)^{-1/2} \tag{23}$$

(23) leads to three conclusions. First, when the relative Doppler spans more than one cell over a CPI, for every 3 dB increase in the effective SNR reduces the minimum spacing to $1/\sqrt{2}$ of its previous value. Second, when $\Delta f = 0$, the two centers cannot be separated. Third, at sufficiently high effective SNR, the minimum spacing falls below $c/2B$.

## IV. AN-RMD ALGORITHM

This section first compensates for the range–Doppler migration, then suppresses signals from nearby range cells, and finally recover the relative scattering components with a continuous atomic norm applied to the ICM.

### A. Range–Doppler compensation method

The RSC motion must be compensated before the ICM is constructed; otherwise, Criterion 1 does not hold.

Let $\boldsymbol{D}(r, m)$ denote the range profile after pulse compression, where $r$ is the range cell index and $m$ is the pulse index. Let $v$ and $a$ denote the radial velocity and acceleration of the RSC at $\eta = 0$. For the $m$-th pulse, the range migration is $\Delta r(m) = -\frac{2}{c}\left(v\eta_m + \frac{1}{2}a{\eta_m}^2\right)f_s$ and the Doppler frequency is $f_{\mathrm{D},c}(m) = \frac{2}{\lambda}(v + a\eta_m)$, where $\eta_m = mT_r$, $f_{\mathrm{s}}$ is the sampling rate, $\lambda$ is the wavelength, and $c$ is the speed of light. When the target approaches the radar, $\Delta r$ is negative and $f_{D,c}$ is positive.

For a range-extended target, we adopt the contrast maximization criterion from ISAR translation compensation, using the full-field sharpness as the objective function:

$$J(v, a) = \frac{\Sigma_{r \in \mathcal{R}}\left|\sum_{m=1}^{M} D(r + \Delta r(m), m)\mathrm{e}^{-\mathrm{j}2\pi\left(v\eta_m + \frac{1}{2}a{\eta_m}^2\right)}\right|^2}{M\sum_{r \in \mathcal{R}}\sum_{m=0}^{M-1}|D(r, m)|^2} \tag{24}$$

with $\mathcal{R}$ is the set of range cells whose energy exceeds a threshold. Each term in the numerator is the coherent integration of the $r$-th range cell over $M$ pulses, and the denominator is the total energy involved. Since the denominator does not depend on the motion parameters, maximizing $J$ is equivalent to maximizing the sum of the coherent integration energies over all range cells.

Equation (24) is nonconvex in $(v, a)$, and the velocity is periodic with period equal to the ambiguity velocity $v_{\mathrm{u}} = \lambda\mathrm{PRF}/2$. The unambiguous range-walk velocity $\tilde{v}_{\mathrm{walk}} = -\tilde{\kappa}\Delta R_g/T_r$ is first estimated from the range migration, and the folded Doppler obtained by coherent integration within the gate gives $\tilde{v}_{\mathrm{mod}} = -(\lambda/2)\hat{f}$; their difference fixes the ambiguity number and hence the initial value.

$$k = \mathrm{round}\left[\frac{\tilde{v}_{\mathrm{walk}} - \tilde{v}_{\mathrm{mod}}}{v_u}\right] \quad v_0 = \tilde{v}_{\mathrm{mod}} + kv_u \tag{25}$$

where $\Delta R_g$ is the displacement of the range-profile centroid within the CPI, $\tilde{\kappa}$ its linear slope, and $\hat{f}$ the folded

Doppler. A local search is then performed around $(v_0, a_0)$, the unwrapped per-pulse residual phases are fitted by least squares to give the correction, and a damped Gauss–Newton iteration on $J$ follows. Then, yield

$$\boldsymbol{\theta}^{(k+1)} = \boldsymbol{\theta}^{(k)} - \mu_k (\boldsymbol{H}_k + \beta_k \boldsymbol{I}_2)^{-1} \boldsymbol{g}_k, \tag{26}$$

where $\boldsymbol{\theta} = (v, a)^T$, $\boldsymbol{g}_k$ and $\boldsymbol{H}_k$ are the gradient and Hessian of $J$, and the step size $\mu_k$ is chosen by Armijo backtracking. At convergence, the iteration returns the local maximizer $(\hat{v}, \hat{a})$ of (24), which is then taken as the pulse-by-pulse compensation parameter.

Subsequently, the compensated echo is denoted as $\tilde{r}(m, t)$, with the residual correlation domain solely reflecting the relative micro-motion.

Of the compensation errors, only the component that varies with slow time invalidates Criterion 1. Let $\Delta f$ be the total residual fast-time-frequency error within the CPI, $T_p$ be the pulse width, and $\Delta R$ be the residual range error. Then, $\varepsilon = \Delta f T_p = \frac{\Delta R}{c/2B}$; for small errors, $\frac{\sigma_2}{\sigma_1} \approx \left(\frac{\pi}{6}\right) \varepsilon$. Constant-delay and constant-Doppler errors, in contrast, shift only the fast-time frequency and leave the rank unchanged.

## B. ICD Range Window

To mask the true target, the jammer makes the jamming and target echoes coincide within the receive window. The overlap introduces additional subspace structure into the ICK, so the overlapping component must be removed.

Let $I_c = [\tau_c, \tau_c + T_p]$ and $I_o = [\tau_o, \tau_o + T_p]$ be the fast-time support intervals of the candidate source and of an overlapping source, and let the delay difference be $\Delta\tau \triangleq \tau_o - \tau_c$. The overlap ratio is defined as

$$\mu \triangleq \frac{|I_c \cap I_o|}{T_p} = \max\left(0, 1 - \frac{|\Delta\tau|}{T_p}\right) \in [0,1] \tag{27}$$

After compensation along the candidate source trajectory, the ICK of the overlapping source is

$$\tilde{C}_p(\eta, t) = \gamma_p(\eta)\, \mathrm{rect}_{\mathrm{ov}}(t)\, e^{j2\pi(2\delta\nu_p/\lambda - K\Delta\tau - K\delta\tau_p)t} \tag{28}$$

The delay difference and the fast-time frequency therefore related by $\frac{K|\Delta\tau|}{1/T_p} = |\Delta\tau|B$. This indicates that, in the ICD, the delay difference is mapped to a fast-time frequency shift through the chirp rate.

Therefore, a band-limiting filter with cutoff frequency $K\tau_g$, centered on the candidate source, therefore retains only the components within a window of half-width $\tau_g$.The relative frequency parameter domain is taken as $\Omega_{\mathrm{rel}} = [-f_g, f_g]$, then

$$f_g = K\tau_g = \frac{BL_g}{cT_p}, \quad L_g \geq \rho L \tag{29}$$

Here, $L$ is the target length, available a priori, $L_g$ is the range-window width in the ICD, and $\rho$ is the window-width coefficient. Typically, $L_g$ is an order of magnitude larger than the target length.

With the range–Doppler compensated echo $\tilde{r}(m, t)$ as input, the ICM is constructed and then band-limited in the frequency domain to obtain the in-window observation:

$$\boldsymbol{Z}_\tau^g = \boldsymbol{W}[\boldsymbol{Z}_\tau(m, n)] \tag{30}$$

In (30), $W$ is a band-limiting operator on a zero-padded fast-time spectral grid that retains only the components with $|f| \leq f_g$.

## C. Observation Model and Discrimination Problem

With noise and model errors included, the in-window observation is decomposed as

$$\begin{gathered} \boldsymbol{Z}_\tau^g = \boldsymbol{a}\boldsymbol{b}^{\mathrm{H}} + \boldsymbol{S} + \boldsymbol{E} \\ \mathrm{s.t.}\ \|\boldsymbol{b}\|_2 = 1, \boldsymbol{S}\boldsymbol{b} = 0 \end{gathered} \tag{31}$$

where $\boldsymbol{a}$ denotes a complex amplitude, $\boldsymbol{b}$ is the fixed fast-time pattern, $\boldsymbol{S} \in C^{M \times N}$ is the micro-motion component not explained by the fixed pattern, and $\boldsymbol{E}$ represents noise and model errors. The constraint $\boldsymbol{S}\boldsymbol{b} = 0$ requires every row of $\boldsymbol{S}$ to be orthogonal to $\boldsymbol{b}$.

By incorporating (31), Criterion 1 can be further expressed as a binary hypothesis testing problem:

$$\begin{gathered} H_0: \boldsymbol{S} = 0 \\ H_1: \boldsymbol{S} \neq 0 \end{gathered} \tag{32}$$

Here, $H_0$ is the rank-one hypothesis, in which the observation is a fixed pattern with an arbitrary complex amplitude. Point-target and fixed-template repeater jamming both belong to $H_0$. $H_1$ is the higher-rank hypothesis, which allows patterns beyond the fixed one.

From (18), the micro-motion component consists of products of several fast-time patterns and complex coefficients. Expanding the fast-time frequency to first order over the CPI, each pattern is parameterized by the continuous parameter $\boldsymbol{\vartheta} = (f, \dot{f})$. The envelope of the $q$-th pattern is taken as constant within the CPI, so the pattern is written as

$$\boldsymbol{b}_q(\eta, t) = w_q(t) e^{j2\pi t[f_q + \dot{f}_q(\eta - \eta_0)]} \tag{33}$$

where $w_q(t)$ denotes the fast-time envelope, $f_q$ is the fast-time frequency, and $\dot{f}_q$ its first-order rate of change over slow time.

To avoid the grid mismatch of a discrete dictionary, the $q$-th atom is defined in continuous form:

$$\begin{gathered} [\boldsymbol{B}_{\vartheta_q}(u_q)]_{m,n} = u_m w_n\, e^{j2\pi t_n[f_q + \dot{f}_q(\eta_m - \eta_0)} \\ \mathrm{s.t.}\ \|\boldsymbol{w}_q\|_2 = 1 \end{gathered} \tag{34}$$

where $w_{q,n} = \boldsymbol{w}_q(t_n)$ are the normalized envelope samples of the $q$-th atom, $u_q$ is the inter-pulse complex coefficient vector of the $q$-th atom. To make each atom satisfy the orthogonality constraint with the fixed pattern, its orthogonal-complement projection $\boldsymbol{B}_{\vartheta_q,b}(\boldsymbol{u}_q) = \boldsymbol{\mathcal{B}}_{\vartheta_q}(\boldsymbol{u}_q)\boldsymbol{P}_b^{\perp}$, with $\boldsymbol{P}_b^{\perp} = \boldsymbol{I}_N - \boldsymbol{b}\boldsymbol{b}^{\mathrm{H}}$.

With an $\ell_2$-norm constraint on $\boldsymbol{u}_q$, and a sparsity penalty on the number of atoms, the vector-valued atomic norm is

$$\|\boldsymbol{S}\|_{A(\boldsymbol{b})} = \inf_{n_a,\boldsymbol{\vartheta}_q,\boldsymbol{u}_q} \left\{ \sum_{q=1}^{n_a} \|\boldsymbol{u}_q\|_2 : \boldsymbol{S} = \sum_{q=1}^{n_a} \boldsymbol{B}_{\vartheta_q,b}(\boldsymbol{u}_q) \right\} \tag{35}$$

with $n_a$ is the number of atoms and $\{\boldsymbol{\vartheta}_q\}_{q=1}^{n_a} \in \boldsymbol{\Theta}_{\mathrm{rel}}$ with $\boldsymbol{\Theta}_{\mathrm{rel}}$ the continuous parameter domain.

To estimate the fixed pattern and the micro-motion component under the $H_1$ hypothesis, the decomposition, the orthogonality constraint, and the atomic-norm constraint are combined into a joint optimization problem:

$$\begin{gathered} \min_{\boldsymbol{a},\boldsymbol{b},\boldsymbol{S}} \frac{1}{2\sigma_w^2} \|\boldsymbol{Z}_\tau^g - \boldsymbol{a}\boldsymbol{b}^H - \boldsymbol{S}\|_F^2 + \lambda_0 \|\boldsymbol{S}\|_{A(b)} \\ \text{s.t.} \|\boldsymbol{b}\|_2 = 1, \boldsymbol{S}\boldsymbol{b} = 0 \end{gathered} \tag{36}$$

where $\lambda_0$ is the regularization parameter that controls the number of micro-motion patterns.

(36) is convex in $\boldsymbol{S}$ and $\boldsymbol{a}$, non-smooth with respect to $\boldsymbol{b}$, and jointly non-convex over all three variables.

## D. Alternating Optimization for Micro-Motion Component Recovery

This section solves (36) via an alternating inner-outer optimization. In the inner layer, the fast-time pattern is fixed to estimate the micro-motion component, while in the outer layer, the micro-motion component is fixed to update the fast-time pattern.

### 1) Inner-Layer iteration

Let $\boldsymbol{a}^{(k)}$ and $\boldsymbol{b}^{(k)}$ be the estimates at the $k$-th outer iteration. Subtracting the fixed component from the observation gives $\boldsymbol{R}_s^{(k)} = \boldsymbol{Z} - \boldsymbol{a}^{(k)}(\boldsymbol{b}^{(k)})^H$. The subproblem for the micro-motion component is formulated as:

$$\boldsymbol{S}^\star = \arg\min_{\boldsymbol{S}} \frac{1}{2\sigma_w^2} \|\boldsymbol{R}_s^{(k)} - \boldsymbol{S}\|_F^2 + \lambda_0 \|\boldsymbol{S}\|_{A(b)} \tag{37}$$

where $\boldsymbol{S}^\star$ denotes the optimal solution of the subproblem.

(37) is a vector-valued continuous atomic norm problem, which is solved with the Sliding Frank–Wolfe (SFW) algorithm. Let $\boldsymbol{\Lambda}^{(l)} \subset \boldsymbol{\Theta}_{\mathrm{rel}}$ be the set of atom parameters at $l$-th iteration, and $\boldsymbol{B}_q = \boldsymbol{B}_{\vartheta_q,b}$ be the $q$-th projected atom. Then, the micro-motion component at the $l$-th iteration is $\boldsymbol{S}^{(l)} = \sum_{q \in \Lambda^{(l)}} \boldsymbol{B}_q \left(\boldsymbol{u}_q^{(l)}\right)$, and the residual is given by $\boldsymbol{G}^{(l)} = \boldsymbol{R}_s^{(k)} - \boldsymbol{S}^{(l)}$.

The continuous dual spectrum is defined as the maximum correlation between the residual and each atom:

$$d^{(l)}(\vartheta) = \frac{1}{\sigma_w^2} \left\| \boldsymbol{\mathcal{B}^*}_{\vartheta,b}\left(\boldsymbol{G}^{(l)}\right) \right\|_2 \tag{38}$$

If the dual spectral peak at $\boldsymbol{\vartheta}^{(l+1)}$ exceeds the threshold in (39), this atom is added to the atom parameter set; otherwise, the set remains unchanged. The atom-set update rule is as follows:

$$\boldsymbol{\Lambda}^{(l+1)} = \left\{ \begin{gathered} \boldsymbol{\Lambda}^{(l)} \cup \{\boldsymbol{\vartheta}^{(l+1)}\}, d^{(l)}\left(\boldsymbol{\vartheta}^{(l+1)}\right) > \lambda_0 + \epsilon_{\mathrm{FW}}, \\ \boldsymbol{\Lambda}^{(l)}, \text{otherwise} \end{gathered} \right. \tag{39}$$

Here, $\boldsymbol{\vartheta}^{(l+1)} = arg \max\limits_{\boldsymbol{\vartheta} \in \boldsymbol{\Theta}_{\mathrm{rel}}} d_l(\vartheta)$, and $\varepsilon_{FW}$ is the convergence tolerance for support growth.

Once the parameter set is fixed, the synthesis operator is $\boldsymbol{D}\boldsymbol{u} = \sum_{q \in \Lambda^{(l+1)}} \boldsymbol{B}_q(\boldsymbol{u}_q)$. Then, (37) can be further reformulated as

$$\min_{\boldsymbol{u}_q} \frac{1}{2\sigma_w^2} \|\boldsymbol{R}_s - \boldsymbol{D}\boldsymbol{u}\|_F^2 + \lambda_0 \sum_{q \in \Lambda^{(l+1)}} \|\boldsymbol{u}_q\|_2 \tag{40}$$

This is a block-sparse proximal problem. Starting from the current coefficients, the coefficients and atom parameters are updated over the fixed parameter set.

$$\begin{aligned} \boldsymbol{v}_q^{(j)} &= \boldsymbol{u}_q^{(j)} - \frac{1}{\sigma_w^2 L_\nabla} \boldsymbol{D}^H\left(\boldsymbol{D}u^{(j)} - \boldsymbol{R}_s\right) \\ \boldsymbol{u}_q^{(j+1)} &= \left(1 - \lambda_0 / L_\nabla \left\|\boldsymbol{v}_q^{(j)}\right\|_2\right)_+ \widetilde{\boldsymbol{u}}_q^{(j)} \\ \boldsymbol{\vartheta}_q^{(j+1)} &= \Pi_{\boldsymbol{\Theta}_{\mathrm{rel}}} \left( \boldsymbol{\vartheta}_q^{(j)} - \left(\alpha_q \boldsymbol{H}_q^{(j)} + \boldsymbol{\beta}_q \boldsymbol{I}\right)^{-1} \boldsymbol{g}_q^{(j)} \right) \end{aligned} \tag{41}$$

where $g_q^{(j)}$ and $H_q^{(j)}$ are the gradient and Hessian of (40) with respect to $\vartheta_q$; $\alpha_q$ is the step size, and $\beta_q$ is the damping factor. $\Pi_{\Theta_{\mathrm{rel}}}$ denotes projection onto the parameter domain, and $L_\nabla$ is the Lipschitz constant of the gradient of data-fitting term, given by the spectral norm of the synthesis operator over the current active set as $L_\nabla = \kappa_L \|\boldsymbol{D}_u\|_2^2 / {\sigma_w}^2$.

The inner-layer iteration stops when the dual spectral peak does not exceed $\lambda + \epsilon_{\mathrm{FW}}$ and the relative change of the coefficients falls below a given tolerance, at which point $\boldsymbol{S}^{(k+1)} = \boldsymbol{S}^\star$.

### 2) Outer-Layer Update

With $\boldsymbol{S}^{(k+1)}$ fixed, let $\boldsymbol{A}^{(k+1)} = \boldsymbol{Z} - \boldsymbol{S}^{(k+1)}$. The subproblem for $\boldsymbol{a}$ and $\boldsymbol{b}$ is

$$\min_{\|\boldsymbol{b}\|_2 = 1, \boldsymbol{a}} \left\| \boldsymbol{A}^{(k+1)} - \boldsymbol{a}\boldsymbol{b}^H \right\|_{\mathrm{F}}^2 \tag{42}$$

whose alternating least-squares solution is

$$\begin{gathered} \boldsymbol{A}^{(k+1)} = \boldsymbol{Z} - \boldsymbol{S}^{(k+1)} \\ \boldsymbol{a}^{(k+1)} = \boldsymbol{A}^{(k+1)} \boldsymbol{b}^{(k)} \\ \boldsymbol{b}^{(k+1)} = \frac{\left(\boldsymbol{A}^{(k+1)}\right)^H \boldsymbol{a}^{(k+1)}}{\left\| (\boldsymbol{A}^{(k+1)})^H \boldsymbol{a}^{(k+1)} \right\|_2} \end{gathered} \tag{43}$$

When $\lambda_0 > 0$, the atom projection depends on $\boldsymbol{b}$; therefore, (42) minimizes only the data-fitting term of (36). After $\boldsymbol{b}$ is updated, the atoms are reconstructed from the new $\boldsymbol{b}$, followed by a spherical retraction and Armijo acceptance, The spherical gradient and the retraction point are given by

**Algorithm 1** AN-RMD

**Input:** $\boldsymbol{Z}$, $\lambda_0$, $\sigma_w^2$, $\boldsymbol{a}^{(0)}$, $\boldsymbol{b}^{(0)}$, $\boldsymbol{\Theta}_{\mathrm{rel}}$, $\epsilon_{\mathrm{FW}}$, $K_{\max}$, $L_{\max}$, $\epsilon_{tol}$, $L$, $L_g$, $M$, $K_{\mathrm{in}}$, $K_{\mathrm{out}}$, $\varrho$, $\gamma$, $\alpha$.

1: Initialize $k = 0$, $\boldsymbol{S}^{(\boldsymbol{0})} = 0$, $\boldsymbol{\Lambda} = \emptyset$;

2: repeat

3: Compute $\boldsymbol{R}_s^{(k)} = \boldsymbol{Z} - \boldsymbol{a}^{(k)}(\boldsymbol{b}^{(k)})^H$; initialize $l = 0$ and $\boldsymbol{\Lambda}^{(0)} = \emptyset$, and fix $\boldsymbol{b} = \boldsymbol{b}^{(k)}$;

4: repeat

5: Compute $\boldsymbol{G}^{(l)} = \boldsymbol{R}_{\mathrm{s}} - \boldsymbol{S}^{(l)}$ and $\boldsymbol{d}^{(l)}(\vartheta)$ with (38);

6: Set $\boldsymbol{\Lambda}^{(l+1)}$ by (39), and update $\boldsymbol{u}_q$ and $\boldsymbol{\vartheta}_q$ by (41);

7: Compute $\boldsymbol{S}^{(l+1)} = \sum_{q \in \Lambda^{(l+1)}} \boldsymbol{B}_{\vartheta_q,b}(\boldsymbol{u}_q)$ and set $l = l + 1$;

8: until the relative change of $\boldsymbol{u}_q$ is below $\epsilon_{tol}$, or $l \geq L_{\max}$;

9: Set $\boldsymbol{S}^{(k+1)} = \boldsymbol{S}^{(l)}$, $\boldsymbol{\Lambda} = \boldsymbol{\Lambda}^{(l)}$, and $\boldsymbol{A}^{(k+1)} = \boldsymbol{Z} - \boldsymbol{S}^{(k+1)}$; update $\boldsymbol{a}^{(k+1)}$ and $\boldsymbol{b}^{(k+1)}$ by (43); when $\lambda_0 > 0$, reconstruct the atoms with $\boldsymbol{b}^{(k+1)}$ using the spherical retraction and Armijo acceptance;

10: Set $k = k + 1$;

11: until the relative change of (36) is below $\epsilon_{tol}$ or $k \geq K_{\max}$;

12: Partition $\boldsymbol{\Lambda}_{in}$ and $\boldsymbol{\Lambda}_{out}$ by (46), and compute $U_{\mathrm{out}}$ by (47);

13: Compute $\boldsymbol{Z}'_{out} = \boldsymbol{Z}_{out} - \boldsymbol{S}_{\Lambda_{in}}(\Omega_{out})$; project out the subspace spanned by the left singular vectors of $\boldsymbol{Z}'_{out}$ that satisfy ${\sigma_i}^2 > \tau{\sigma_w}^2(\sqrt{M} + \sqrt{K_{out}})^2$, and compute $\boldsymbol{Z}_U$ by (48);

14: Perform the rank-one fit (49) to obtain $b$, $a$, and $R$; compute $T_\perp$ and $\nu_\perp$ by (50);

15: Compute $C$ by (51).

**Output:** $C$.

$$
\begin{gathered}
\boldsymbol{g}_b = \frac{1}{{\sigma_w}^2}(I - \boldsymbol{b}\boldsymbol{b}^H)\big(((\boldsymbol{S}(b) - \boldsymbol{Z})^H)\boldsymbol{a}(b)\big) \\
\boldsymbol{b}^+ = \frac{\boldsymbol{b} - \mu_b \boldsymbol{g}_b}{\|\boldsymbol{b} - \mu_b \boldsymbol{g}_b\|_2}
\end{gathered}
\tag{44}
$$

where $\mu_b$ is the backtracking step size, and $\boldsymbol{a}(b)$ and $\boldsymbol{S}(b)$ denote the solutions to (40). If the decrease in the objective value falls below a threshold or the tangential gradient vanishes $b$, remains unchanged.

When $\lambda = 0$, the regularization term vanishes, and (42) reduces to the exact alternating least squares for the debiasing stage. Its solution is given by

$$
\begin{gathered}
\boldsymbol{u}^{(j+1)} = \left({\boldsymbol{D}_u}^H \boldsymbol{D}_u\right)^\dagger {\boldsymbol{D}_u}^H \left(\boldsymbol{Z} - \boldsymbol{a}^{(j)}(\boldsymbol{b})^H\right) \\
\boldsymbol{a}^{(j+1)} = \left(\boldsymbol{Z} - {\boldsymbol{D}_u}^{(j+1)}\right)\boldsymbol{b}^{(j)}
\end{gathered}
\tag{45}
$$

After the alternating iterations converge, $b$ is updated by substituting $\boldsymbol{A} = \boldsymbol{Z} - \boldsymbol{D}_u$ into (43). This stage keeps the atom set fixed and merely removes the shrinkage of the inter-pulse coefficients caused by the atomic norm.

The inner and outer iterations alternate. With $\boldsymbol{b}$ fixed, the inner Frank–Wolfe steps do not increase the objective value of (36); the outer step updates $\boldsymbol{b}$ and thereby changes the atomic norm through $\boldsymbol{P}_b^\perp$, so it is accepted only if the spherical retraction and the Armijo test applied to (36) do not increase that value. The outer iteration terminates when the relative change in the objective value falls below a given tolerance

## E. Rank-One-Sufficiency-Based Three-Class Decision

Mixed sources inside the ICD range window can produce fast-time components beyond the fixed pattern and cause misjudgments in the rank-one test. Guided by the target-size prior, this section partitions the atom parameter set into in-size and out-of-size subsets, constructs a subspace from the out-of-size subset, projects it out of the in-window observation, and applies the rank-one sufficiency test to the residual.

### 1) Atom Attribution

The equivalent delay offset and the fast-time frequency are related by $\delta\tau = -f/K$. The target's own micro-motion originates from scattering centers within its physical extent; therefore, it satisfies $|\delta\tau_q| \leq L/c$. The parameter set is accordingly partitioned into

$$
\Lambda_{in} = \left\{q: |\delta\tau_q| \leq \tfrac{L}{c}\right\} \quad \Lambda_{out} = \left\{q: \tfrac{L}{c} < |\delta\tau_q| \leq \tfrac{L_g}{c}\right\} \tag{46}
$$

where $\Lambda_{in}$ denotes the in-size parameter set, and $\Lambda_{out}$ represents the out-of-size parameter set within the range window.

The inter-pulse coefficients of all atoms in $\Lambda_{out}$ are normalized and arranged column-wise:

$$
\boldsymbol{U}_{\mathrm{out}} = \left[\frac{\boldsymbol{u}_q}{\|\boldsymbol{u}_q\|_2}\right]_{q \in \Lambda_{\mathrm{out}}} \tag{47}
$$

The inter-pulse subspace of the out-of-size mixed sources is spanned by the columns of $\Lambda_{out}$. When the mixed sources are weak or the parameter estimates are mismatched, $U_{\mathrm{out}}$ may not span all mixed-source atoms. An out-of-size observation with the in-size leakage removed is therefore constructed as $\boldsymbol{Z}'_{out} = \boldsymbol{Z}_{out} - \boldsymbol{S}_{\Lambda_{in}}(\Omega_{out})$, where $\boldsymbol{S}_{\Lambda_{in}}(\Omega_{out})$ contains the reconstructed values of the target atoms in $\boldsymbol{\Lambda}_{in}$ over the out-of-window band. A singular value decomposition (SVD) of $\boldsymbol{Z}'_{out}$ retains the left singular vectors $U_r$ whose singular values satisfy ${\sigma_i}^2 > \tau{\sigma_w}^2(\sqrt{M} + \sqrt{K_{out}})^2$. The projection set is

$$
\boldsymbol{U} = \mathrm{orth}([\boldsymbol{U}_{\mathrm{out}}, \boldsymbol{U}_r]) \quad P_U = \boldsymbol{U}\boldsymbol{U}^H \quad \boldsymbol{Z}_U = (\boldsymbol{I} - \boldsymbol{P}_U)\boldsymbol{Z}_{in} \tag{48}
$$

where $\mathrm{orth}(\cdot)$ returns an orthonormal basis of the column span.

Finally, a rank-one fitting is performed on the observation $\boldsymbol{Z}_U$, yielding:

$$
\widehat{\boldsymbol{b}} = \arg\max_{\|\widehat{\boldsymbol{b}}\|_2 = 1} \|\boldsymbol{Z}_U \widehat{\boldsymbol{b}}\| \quad \widehat{\boldsymbol{a}} = \boldsymbol{Z}_U \widehat{\boldsymbol{b}} \quad \boldsymbol{R} = \boldsymbol{Z}_U - \widehat{\boldsymbol{a}}\widehat{\boldsymbol{b}}^H \tag{49}
$$

Three-class decision

The test statistic is constructed as

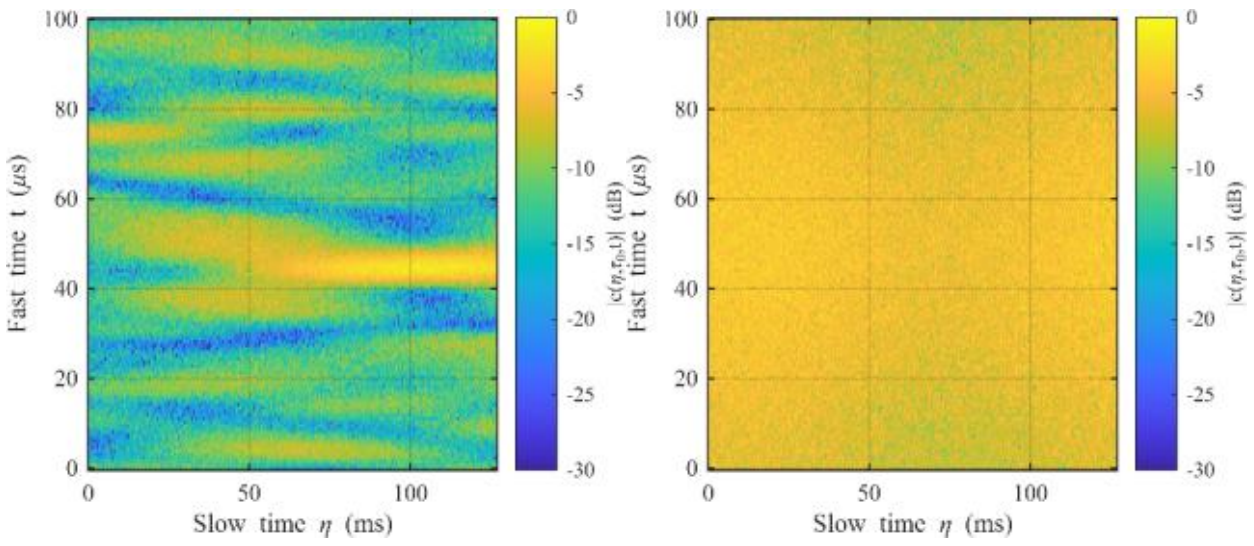

(a) True target (b) Fixed-template jamming

Fig. 2. Comparison of ICM Magnitudes

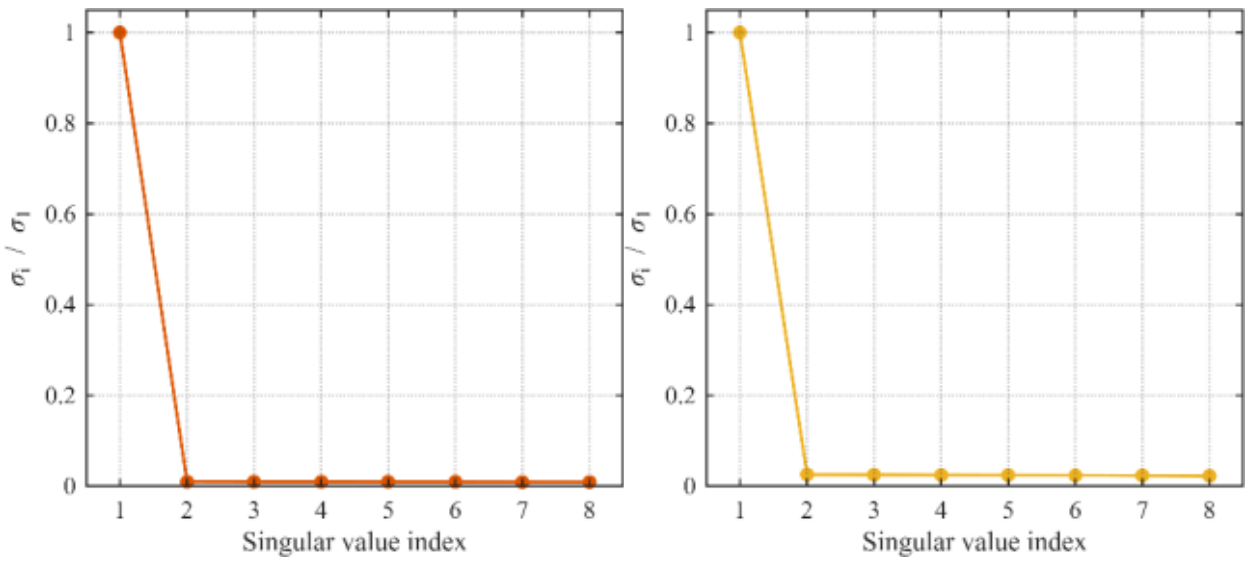

(a) Point-target jamming (b) Fixed-template jamming

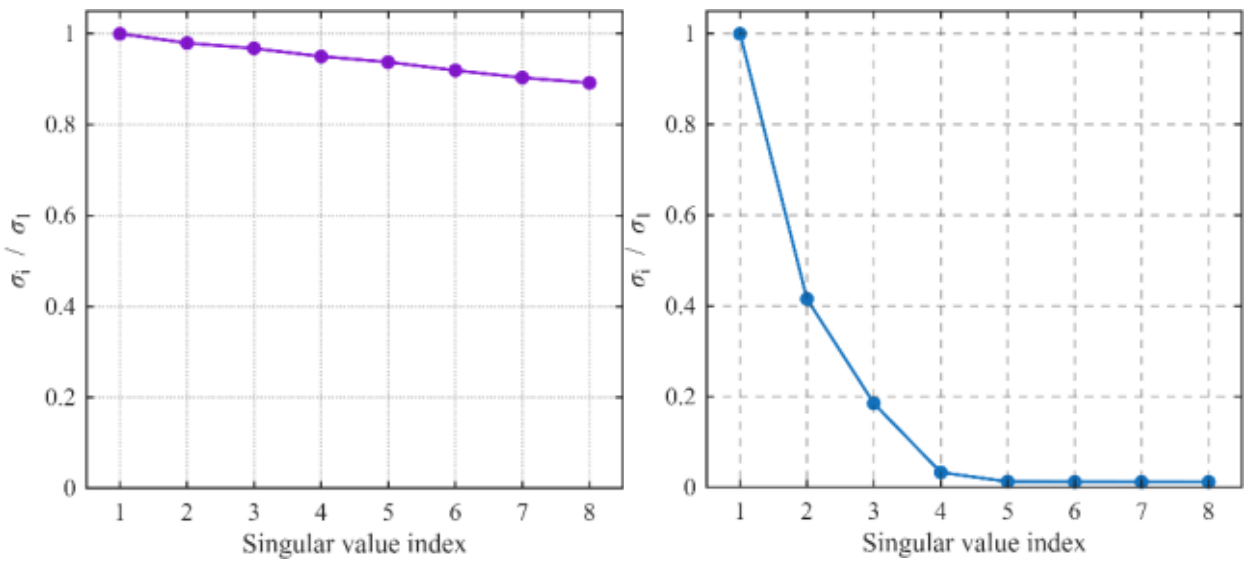

(c) Noise (d) True target

Fig. 3. Singular Value Spectra of the ICM for Different Signals

$$
\begin{gathered}
T_\perp = \frac{2\|\boldsymbol{R}\|_F^2}{\sigma_w^2} \\
\nu_\perp = 2(M - n_U - 1)(K_{\text{in}} - 1) \\
q_\perp = \gamma\chi^2_{\nu_\perp}(1 - \alpha)
\end{gathered}
\tag{50}
$$

where $n_U = rank(U)$, $K_{\text{in}}$ is the number of orthogonal frequency bins in the in-window band, $\gamma$ is a safety factor, and $\alpha$ is the significance level.

Based on $\nu_\perp$ and $T_\perp$, the final three-class decision criterion is

$$
C = \begin{cases}
\text{Undecidable}, \nu_\perp \leq 0 \text{ or } (\boldsymbol{\Lambda}_{\text{in}} = \emptyset, T_\perp > q_\perp), \\
\text{Ture target}, T_\perp > q_\perp, \boldsymbol{\Lambda}_{\text{in}} \neq \emptyset, \\
\text{Repeater jamming}, T_\perp \leq q_\perp.
\end{cases}
\tag{51}
$$

The undecidable class covers two situations: the residual provides too few degrees of freedom for the test, or structure is detected in the residual that no in-size atom can explain, so the structure cannot be attributed to the target. The AN-RMD algorithm is summarized in Algorithm 1.

# V. NUMERICAL RESULTS

In this section, numerical examples are employed to validate the efficacy of the proposed method.

Consider a scenario where the radar transmits an S-band LFM signal with carrier frequency $f_0 = 3\text{GHz}$, bandwidth $B = 10\text{MHz}$, and pulse width $T_p = 100\text{us}$. Each CPI contains $\text{M} = 128$ pulses with a pulse repetition interval $T_r = 1\text{ms}$, and the sampling rate is $f_s = 30\text{MHz}$.

## A. ICD Dimensionality Contrast

The true target is modeled as a range-extended target of total length $L = 20m$. Its velocity is 150 m/s, perpendicular to the radar line of sight, and the target consists of seven scattering centers located at [−10, −7, −4, −1, 2, 6, 10] m. A small maneuver with an acceleration of $2g$ then yields relative radial velocities of $[-1.3, -0.9, -0.5, -0.1, 0.2, 0.8, 1.3]\,\text{m/s}$ across the seven centers, each of which has an independent slow-time amplitude and phase fluctuation.

Two jamming cases are considered: point-target repeater jamming and fixed-template repeater jamming with five scattering components. For the latter, the tap delays of the jamming template are $[-55, -25, 0, 25, 55]\text{ns}$, and the corresponding complex amplitudes are $[1.0\angle 5°, 0.9\angle -15°, 0.8\angle 36°, 0.7\angle 58°, 0.6\angle 88°]$. Both jammers generate false targets moving at 150 m/s.

First, the delay is fixed to the range cell where the candidate source is located, and the ICM of the true target and the fixed-template repeater jamming are constructed separately. The magnitudes of the motion-compensated ICM in both scenarios are shown in Fig. 2, with Figs. 2(a) and 2(b) corresponding to the true target and the fixed-template repeater jamming, respectively.

The magnitude in Fig. 2(a) exhibits a pronounced variation over slow time, whereas it remains nearly constant throughout the CPI in Fig. 2(b). This contrast precisely reflects the distinct evolution of their fast-time patterns within the CPI.

Fig. 3. presents the normalized singular-value spectra of the ICM for four signals: point-target repeater jamming, fixed-template repeater jamming, noise and the true target. The true target exhibits multiple prominent singular values, indicating the presence of multiple fast-time patterns. In contrast, for both jamming types, the spectrum drops sharply after the first component, indicating only a single fast-time pattern. These results corroborate Criterion 1 and confirm the feasibility of jamming identification within the ICK.

## B. Accuracy Verification of the Compensation Algorithm

The accuracy of range–Doppler migration

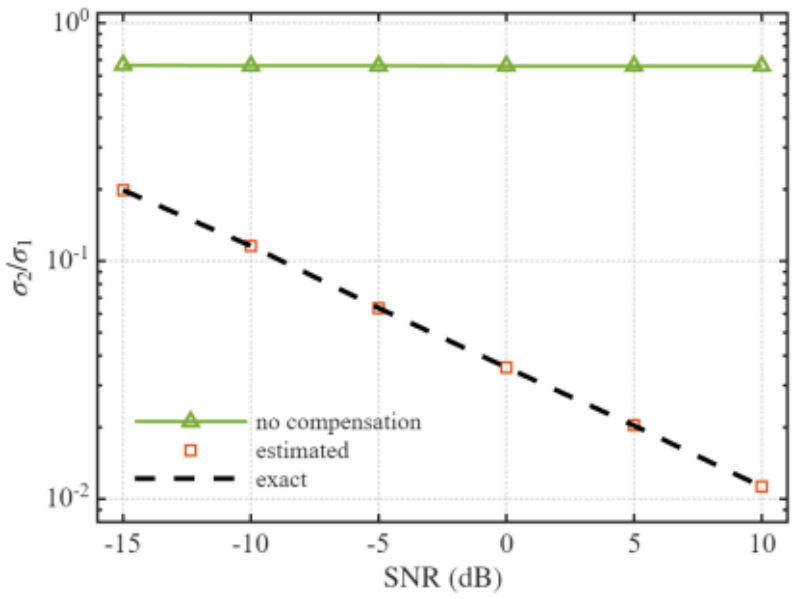

(a) Second-to-first singular value ratio

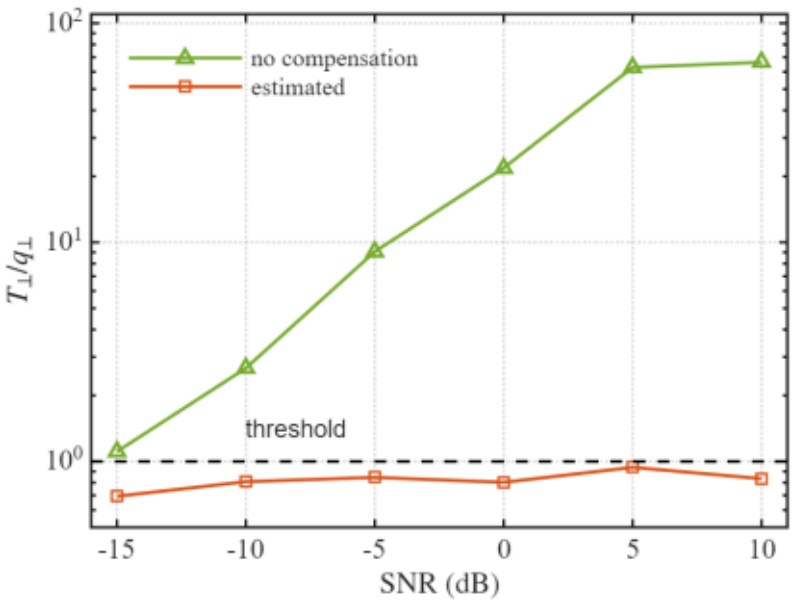

(b) Test statistic

Fig. 4. Rank structure preservation

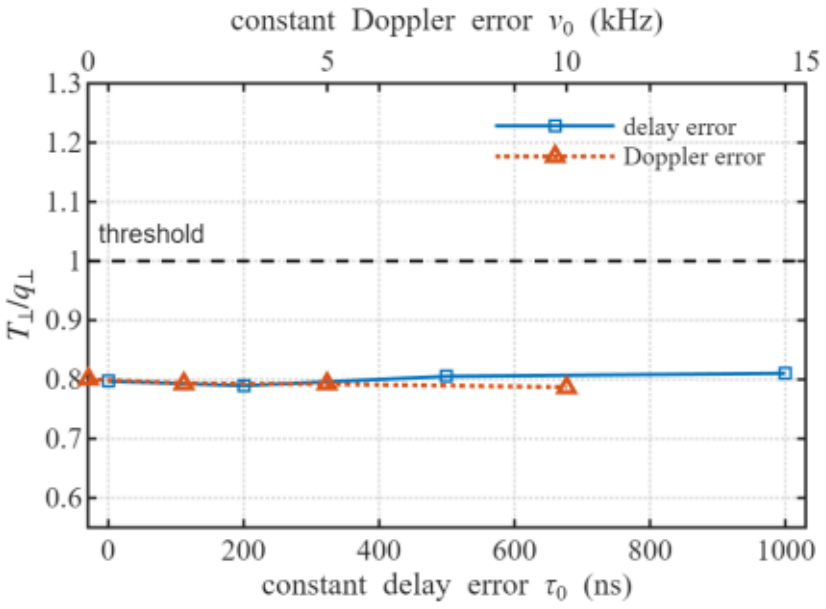

(a) Constant error

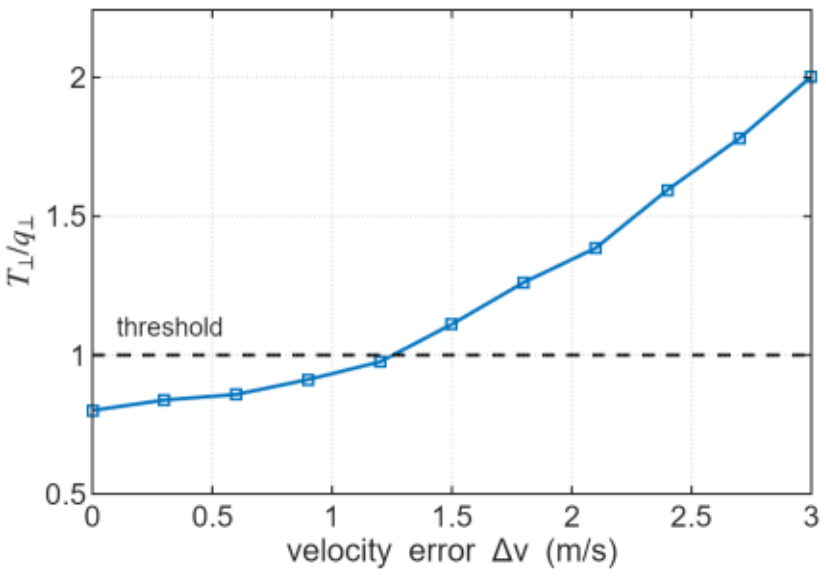

(b) Velocity Error

Fig. 5. Compensation Error Tolerance

compensation directly determines whether Criterion 1 remains valid. A time-varying compensation residual generates spurious fast-time patterns in the ICD, causing rank inflation and thereby misclassifying rank-one repeater jamming as a target. This section tests whether, after compensation, the residual error still raises the second singular value above the decision threshold, thereby verifying the sufficiency of the compensation accuracy.

Four motion states are considered for the candidate source: uniform motion at 105 and 215 m/s, and accelerated motion with an initial velocity of 285 m/s under accelerations of 10 and 50 $m/s^2$. The SNR is set to six levels: −15, −10, −5, 0, 5, and 10 dB. At each level, 100 Monte Carlo trials are performed.

Fig. 4(a) shows the ratio of the second to the first singular value of the ICM for the four motion states. The estimated compensation closely matches the ideal compensation across all six SNR levels, with a relative difference below 1%. Fig. 4(b) shows the test statistics for the four motion states. With estimated compensation, the test statistic remains well below the threshold at all SNR levels, and the effective rank of the jamming signal stays at one. In contrast, without compensation, the jamming is misclassified as a target at every SNR level.

Next, we analyze the error tolerance of the range–Doppler migration compensation. Fig. 5(a) shows the effect of constant errors: as the delay error increases from 0 to 1 μs and the Doppler error from 0 to 10 kHz, neither the ratio of the second to the first singular value nor the test statistic changes noticeably. Fig. 5(b) shows the effect of time-varying errors: for a velocity error within 1 m/s, the ratio of the test statistic to the threshold is 0.93, close to the decision threshold; at a velocity error of 2 m/s, this ratio exceeds the threshold and causes a misclassification. Constant errors therefore leave the decision unchanged, whereas the discrimination criterion is highly sensitive to time-varying errors, consistent with the theoretical analysis.

The analysis in this section shows that the proposed range–Doppler compensation keeps the residual errors within the tolerance, so that the jamming discrimination is unaffected.

## C. Discrimination Algorithm Performance Analysis

All simulations in this section assume that the range–Doppler migration has been compensated, and the focus is on jamming discrimination performance. The target and jamming parameters are the same as in Section A. We first consider the single-candidate-source scenario, in which the received echo contains exactly one of the following: a true target, fixed-template repeater jamming, or point-target repeater jamming. The SNR of the candidate source varies from −15 to 20 dB, and 100 independent Monte Carlo trials are run at each SNR. We record the probability of correct discrimination and the test statistic as functions of SNR.

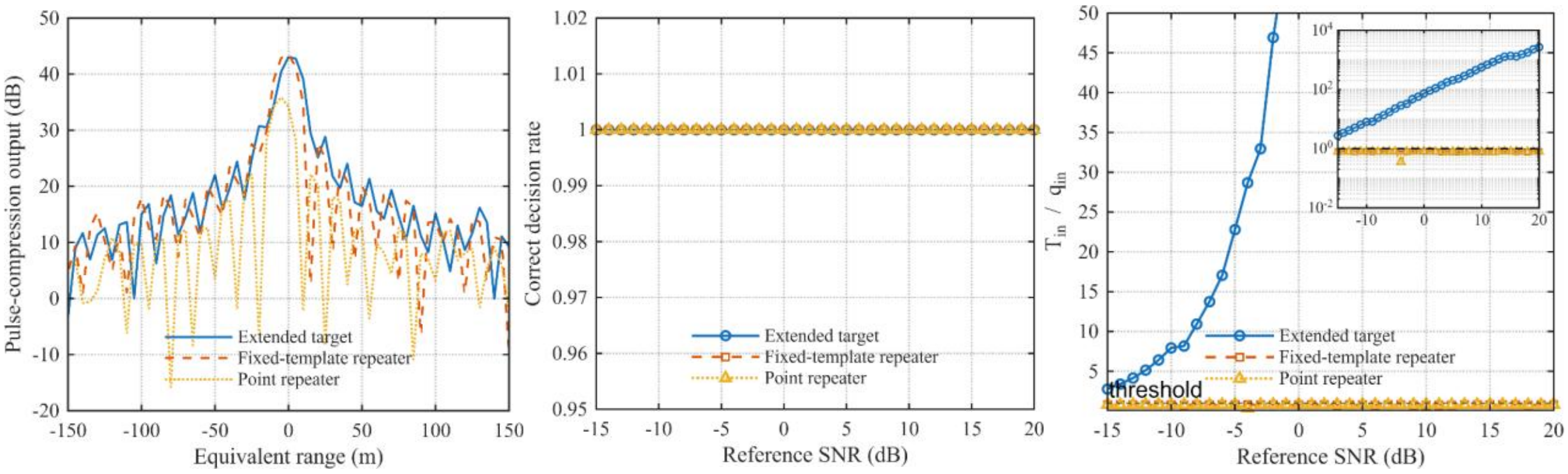

(a) Scenario illustration

(b) Discrimination accuracy

(c) Test statistic

Fig. 6. Results for a single candidate source.

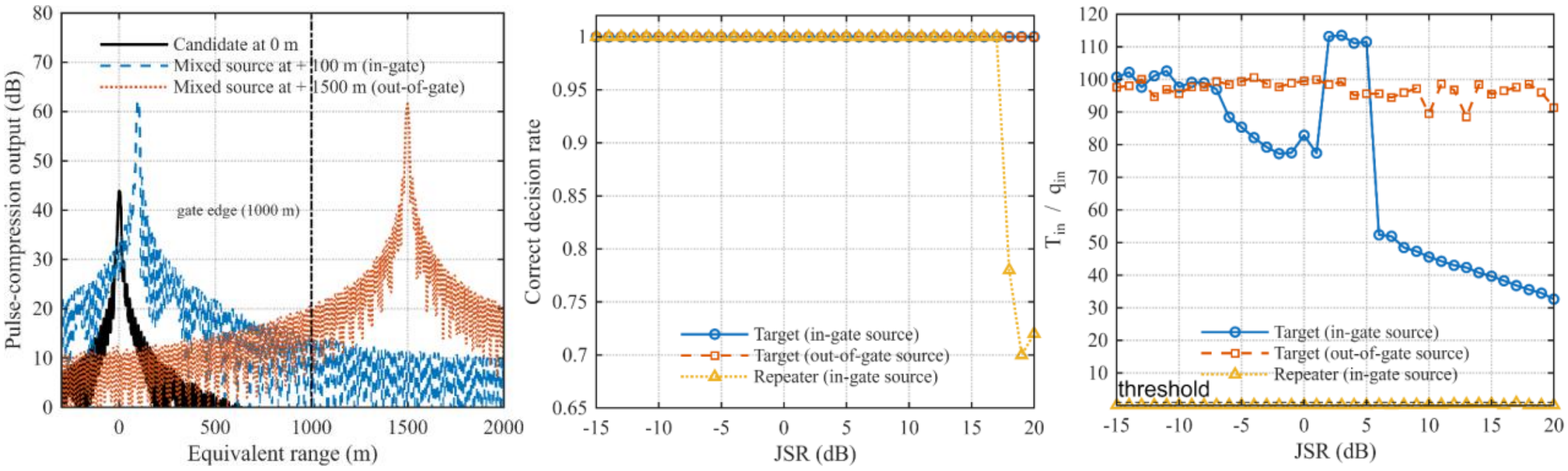

(a) Scenario illustration

(b) Discrimination accuracy

(c) Test statistic

Fig. 7. Results under mixed-source scenarios.

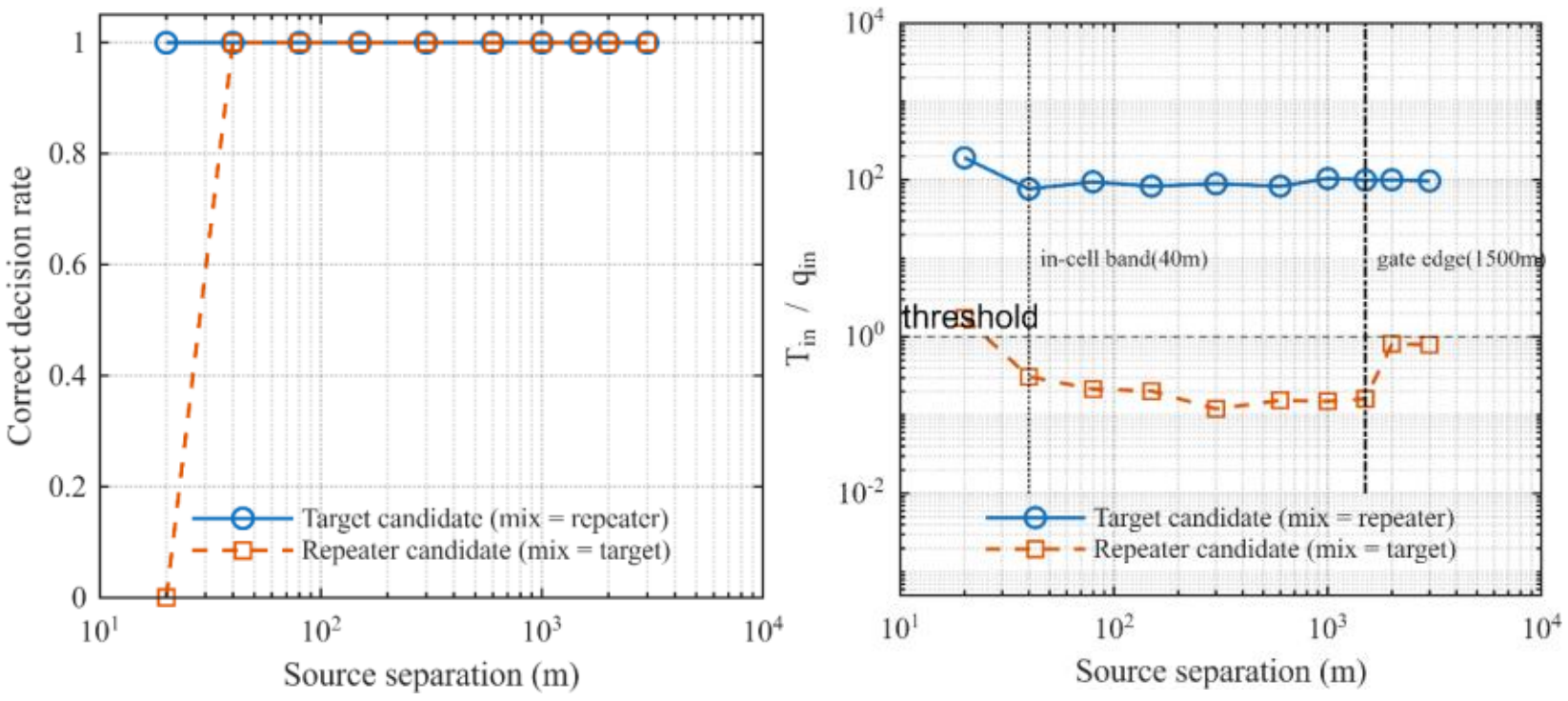

(a) Discrimination accuracy

(b) Test statistic

Fig. 8. Results under varying temporal overlap

Fig. 6(a) shows the matched-filter outputs of the three signals at an SNR of 10 dB. The one-dimensional range profile alone cannot separate the true target from the repeater jamming. Fig. 6(b) shows that, over the SNR range of −15 to 20 dB, the correct-discrimination probability is one for the true target and for both jamming types. Fig. 6(c) shows that the test statistic of the target increases monotonically with SNR and exceeds the threshold by one to three orders of magnitude, whereas the jamming statistic is nearly constant and stays below the threshold.

Temporal overlap between the candidate source and other signals introduces spurious fast-time patterns, thereby increasing the matrix rank and making the jamming prone to being misclassified as a target. The effectiveness of the correlation-domain range window and the algorithm's capability to suppress out-of-size components are further evaluated.

Fig. 7(a) shows the relative positions of the candidate source and the mixed sources. The candidate source is at 0

m with an SNR of 5 dB, and the mixed sources are at +100 m and +1500 m, each with a power 20 dB higher than that of the candidate source. The ICD range window is 2000 m wide, and its boundaries are marked by black dashed lines.

Then, the jamming-to-signal ratio (JSR) of the mixed source relative to the candidate source varies from −15 to 20 dB. At each JSR, 100 independent Monte Carlo trials are run, and we record the correct-discrimination probability and the test statistic as functions of JSR.

Fig. 7(b) shows that, when the candidate source is the true target, the correct-discrimination probability is always one, whether the mixed source lies inside or outside the window. When the candidate source is jamming and the mixed source lies inside the window, this probability is one for power ratios up to 17 dB and falls to about 0.70 over 18 dB. As Fig. 7(c) shows, the target statistic decreases monotonically with the JSR but remains more than one order of magnitude above the threshold even at 20 dB. For jamming, the statistic exceeds the threshold above 17 dB, and the jamming is then misclassified as a target. When the mixed source lies outside the window, the statistic stays stable over the whole range, which shows that the range window in the correlation domain rejects strong out-of-window signals.

The misclassification occurs because, when the mixed source is too strong, part of its fast-time pattern energy falls within the in-size parameter set $\Lambda_{in}$ and is therefore misattributed to the micro-motion component of the candidate source. This energy cannot be removed by the projection, and the resulting residual grows with the mixed-source power, so that the rank-one criterion fails and the jamming is misclassified as a target.

To examine the effect of separation on discrimination performance, the SNR of the candidate source is fixed at 5 dB and the two sources have equal power. Their separation increases from 20 m to 3000 m, covering three regimes: in-size, inside the range window, and outside the range window. The two sources exchange roles: the candidate source is the true target when the mixed source is fixed-template repeater jamming, and vice versa. At each separation, 100 independent Monte Carlo trials are run.

Fig. 8 shows that, when the candidate source is the target, the correct-discrimination probability is one over the entire separation range, and the test statistic stays essentially constant with separation. When the candidate source is jamming and the separation is 20 m, this probability drops to zero and then recovers rapidly as the separation increases. The reason is that, when the separation is smaller than the in-size extent, the pattern of the mixed source falls within the range cell of the candidate source and is not removed by the projection, so that the residual exhibits a non-rank-one structure and the jamming is misclassified as a true target.

## D.Comparison with Existing Methods

Three comparison methods are compared with the proposed algorithm in the same scenario: diagonal integral bispectrum (DIB) detection [30], a time–frequency convolutional neural network (TF-CNN) [31], and fractal-dimension and Rényi-entropy features with a support vector machine (REFD-SVM) [32].

All three comparison methods require training data for data calibration, network training, and classifier training. In the training set, the target consists of seven scattering centers and the fixed-template jamming is simulated with five taps, with the SNR covering −15 to 20 dB. The four algorithms are then tested on a different set of scenarios: the target consists of five scattering centers located at $[-10, -4, -1, 7, 10]\text{m}$ with relative velocities $[-1.1, -0.5, 0, 0.5, 1]\text{m/s}$, and the jamming is fixed-template repeater jamming with four scattering components, whose tap delays are $[-45, -15, 10, 55]\text{ns}$ and complex amplitudes are $[0.9\angle -15°, 0.8\angle 26°, 0.7\angle 48°, 0.6\angle 62°]$.

We first test the performance of the four algorithms in the single-source scenario, with the candidate-source SNR varying from −15 to 20 dB and 100 Monte Carlo trials at each SNR. Fig. 9 shows the probability of correct discrimination versus SNR, where the three panels correspond to the true target, fixed-template jamming, and point-target jamming, respectively. The three comparison methods achieve average probabilities of 0.542, 0.555, and 0.569, respectively, whereas the proposed method achieves one at all SNR levels. The comparison methods fail because their classifiers and thresholds are fixed by the training family; when the number of target scattering centers and the number of jamming taps change simultaneously, the feature distributions shift and the original decision boundary no longer apply. Since the parameters of the proposed method are adaptively estimated from the observations, its performance remains unaffected by scenario variations, demonstrating its robustness and accuracy at low SNR.

Next, we test the performance of the proposed algorithm and the comparison methods when a mixed source is present. The candidate source is at 0 m with an SNR of 5 dB, the mixed sources are at +100 m and +1500 m, and the JSR of the mixed source relative to the candidate source varies from −15 to 20 dB. Fig. 10 shows the correct-discrimination probability of the candidate source for the four methods in the presence of a mixed source. As shown in Fig. 10(a) and (b), when the candidate source is the true target and the mixed source is inside or outside the window, the three comparison methods achieve probabilities of 0, 0.42–0.44, and 0.25–0.54, respectively, whereas the proposed method achieves one in all cases. When the candidate source is fixed-template jamming and the mixed source is inside the window, DIB and REFD-SVM achieve one, TF-CNN achieves 0.43, and the proposed method also achieves one.

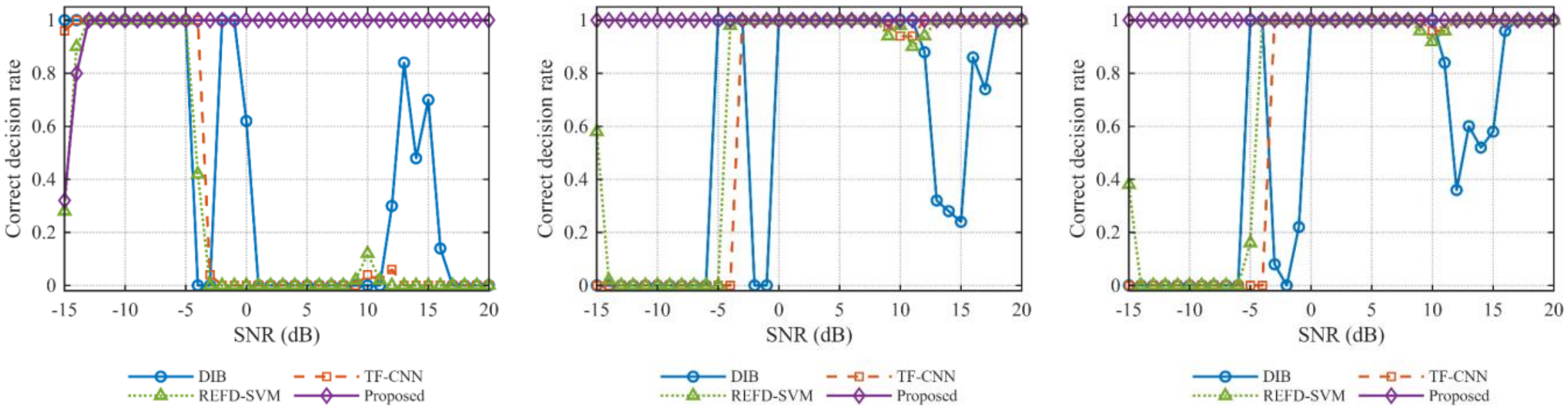

(a) True target

(b) Fixed-template jamming

(c) Point-target jamming

Fig. 9. Results under cross-family single-source scenarios.

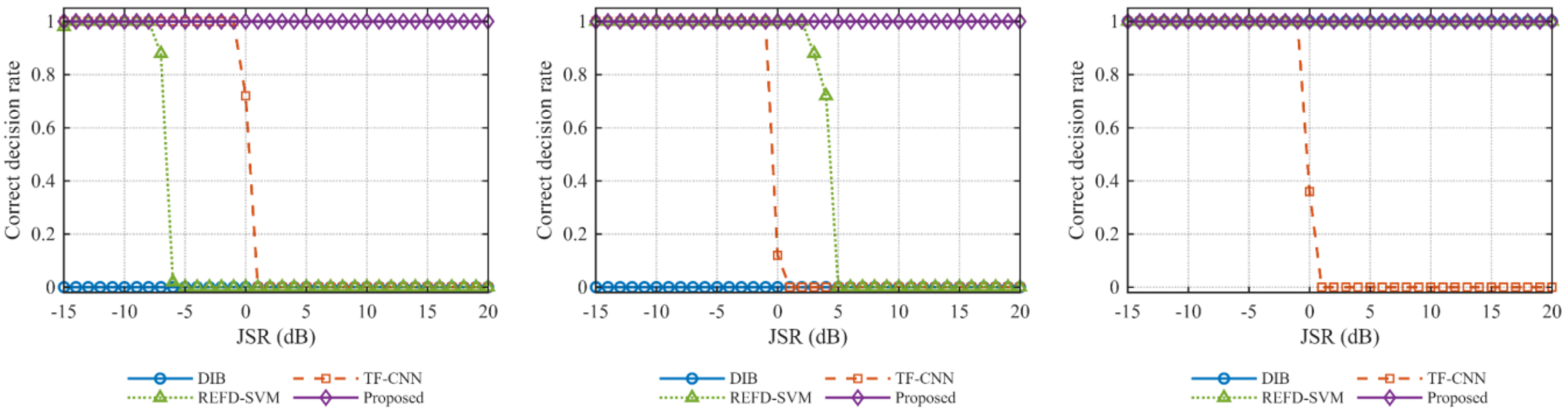

(a) Target candidate, in-window sources

(b) Target candidate, out-of-window sources

(c) Repeater candidate, in-window sources

Fig. 10. Results under mixed-source scenarios.

The three comparison methods rely on global echo features and can only detect the presence of jamming; they cannot resolve the candidate source. When a high-power mixed source appears in an adjacent range cell, the decision boundaries of the three methods are dominated by this strong source, and the resulting misclassification is biased toward the mixed source.

In summary, the proposed method outperforms the three comparison methods and remains robust to scenario changes. This advantage stems from the difference in their discrimination mechanisms: the comparison methods rely on feature distributions learned from training samples, whereas the proposed method relies on a physical distinction, namely the relative micro-motion of the target.

### E. Doppler Resolution Capability

The proposed method relies on the continuous atomic norm, so its Doppler resolution is not constrained by the slow-time Fourier grid. In principle, spectral lines spaced less than one Fourier resolution cell can still be resolved. The following experiment compares the proposed method with the slow-time FFT approach to demonstrate this capability.

The radar parameters are the same as in the preceding sections. The scene consists of two scattering centers of equal energy. They are 10 m apart and lie in the same range cell. The two centers move in opposite directions at $v_{\mathrm{rel}} = \pm \Delta f \lambda / 4$, so that their Doppler separation is exactly $\Delta f = k/T$. Here $k$ is measured in units of the Doppler resolution cell, $1/T$, with $k \in \{0.05, 0.1, 0.25, 0.5, 1, 2\}$ and $\Delta f = 0.39, 0.78, 1.95, 3.91, 7.81, 15.6$ Hz. The inter-pulse complex envelope of each center is held constant, so that slow-time amplitude and phase fluctuations add no extra rank. The SNR is varied from $-20$ to 10 dB. Each point is averaged over 100 Monte Carlo trials.

The comparison method uses the 3 dB peak-to-valley criterion on the slow-time FFT. A slow-time FFT with 8-fold zero-padding is applied to the peak range cell and its adjacent range cells. Local maxima of the normalized spectrum at least 0.5 times the peak amplitude are retained. The two highest of them are taken as the candidate lines. They are declared resolvable if their spacing is at least half a Doppler resolution cell and the valley between them is 3 dB below the weaker peak.

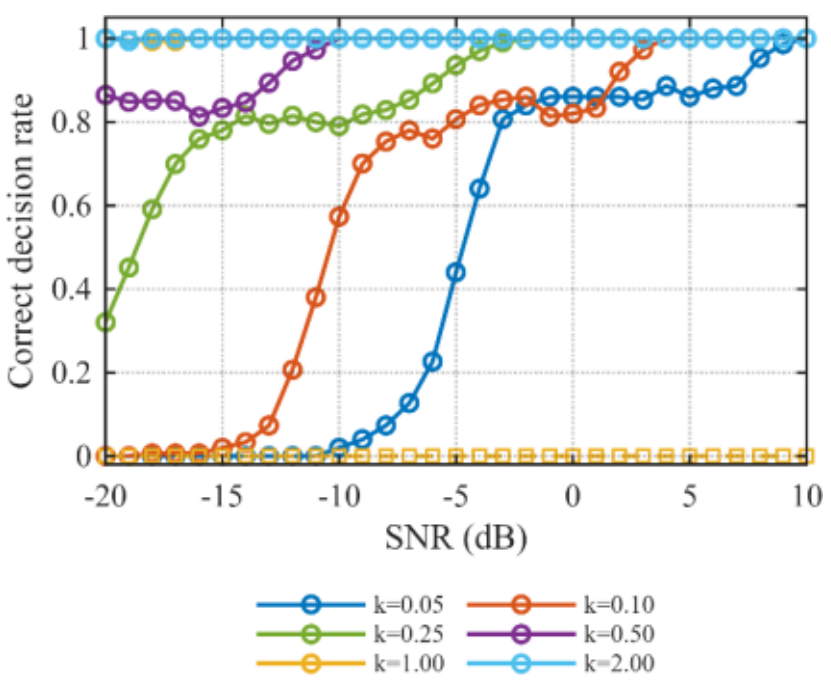

(a) Discrimination accuracy

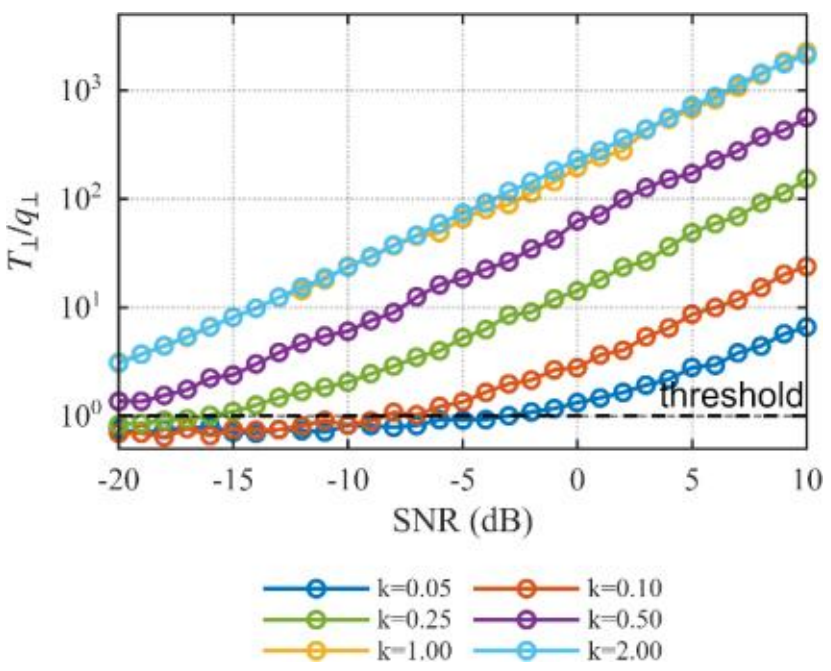

(b) Test statistic

Fig. 11. Results under different Doppler separations.

Fig. 11(a) gives the correct-discrimination probability of both methods against the SNR for the six Doppler separations. Fig. 11(b) gives the test statistic of the proposed method. In Fig. 11(a), the FFT criterion declares the components resolvable at all 31 SNR levels for $k \geq 2$. For $k \leq 1$ it declares them unresolvable at all 31 levels. Its decision therefore barely depends on the SNR. The proposed method returns the correct decision for all six separations. The SNR it requires rises as the separation decreases. Fig. 11(b) shows that, at a fixed SNR, the statistic increases monotonically with $k$. The curves for $k = 1$ and $k = 2$ almost coincide, because the two fast-time patterns are similarly orthogonal. For $k = 0.05$ and $k = 0.1$, the statistic stays below the threshold of 1 at low SNR. It crosses the threshold as the SNR rises and then climbs steeply.

The Doppler resolution of the proposed criterion is not set by the Fourier grid spacing. It is set by the comparison between the second-to-first singular value ratio and the noise floor. This resolution gain comes at the cost of SNR. A tenfold reduction in Doppler separation requires about 20 dB higher SNR.

## F. Computational Complexity Analysis

The proposed algorithm consists of three parts: range–Doppler migration compensation, atomic norm estimation, and decision. Its computational cost is concentrated in the atomic norm estimation, and only this part is analyzed here.

Let $M$ and $N$ denote the number of pulses and the number of fast-time samples, respectively, $n_a = |\Lambda|$ the number of atoms, $N_\vartheta$ the number of grid points over $\Theta_{rel}$, $J$ the number of proximal-gradient inner iterations for the restricted problem, and $K$ and $L$ the outer and inner iteration limits. Each outer iteration contains $L$ inner iterations. The dual-spectrum computation requires one $M \times N$ atom response and the projection $P_b^\perp$ for each grid point, at $O(MN)$ i.e., $O(N_\vartheta MN)$ per search and $O(LN_\vartheta MN)$ per outer iteration. The restricted-problem solution applies the synthesis operator $D$ and its adjoint $D^H$ in each proximal-gradient iteration, each at $O(n_a MN)$, i.e., $O(Jn_a MN)$ per solve and $O(LJn_a MN)$ per outer iteration. The atom-set update and the reconstruction of $S$ cost $O(n_a MN)$, and the template update costs three $M \times N$ operations, i.e., $O(MN)$. The complexity of the atomic norm estimation is therefore $O(KLMN(N_\vartheta + Jn_a))$.

# CONCLUSION

This paper investigates target discrimination under repeater jamming. The relative Doppler components of the scattering centers and their energy distribution are characterized by the RDS. An ICD is then established, in which the number of RDS spectral lines, the fast-time subspace dimension, and the rank of the instantaneous correlation matrix are equivalent. Consequently, discriminating the relative micro-motion reduces to a rank-one test.

To preserve the validity of this criterion under non-cooperative motion, the AN-RMD algorithm is proposed. It first performs range–Doppler migration compensation, then introduces a range window in the ICD to suppress interference from adjacent range cells, and finally estimates the relative scattering components via the atomic norm and yields a decision via the rank-one test using the target size prior.

Extensive simulations validate the proposed algorithm, which clearly outperforms the comparison methods. Future work will test it on measured data in real-world scenarios and combine it with waveform design to improve detection and jamming discrimination performance.

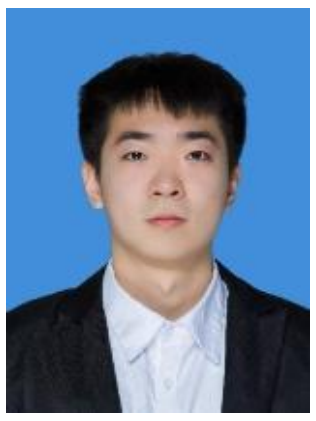

**Xinan Zheng** received the B.E. degree in automation from Northeastern University in 2021. He is currently working toward the Ph.D. degree in Information and Communication Engineering with the National Key Laboratory of Science and Technology on ATR, National University of Defense Technology, Changsha, China.

His current research interests include radar signal processing, bistatic radar, and radar anti-jamming.

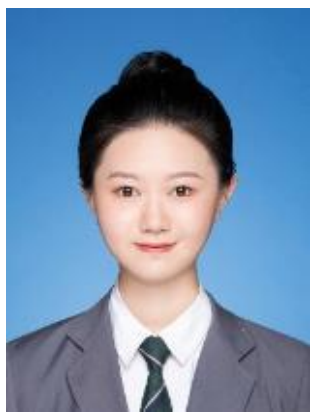

**Chun Li** received the B.E. degree in Electronic Information Engineering from Chongqing University in 2022. She is currently pursuing the Ph.D. degree in Information and Communication Engineering at the National Key Laboratory of Science and Technology on ATR, National University of Defense Technology, Changsha, China.

Her current research focuses include radar signal processing, bistatic radar, and radar imaging technology.

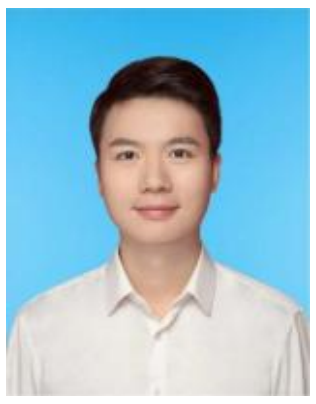

**Jiameng Pan** received the B.E. degree in Zhejiang University in 2013, and the Ph.D. degree in National University of Defense Technology in 2020. He is currently an Associate Professor with the College of Electronic Science and Technology, National University of Defense Technology.

His main research interests include radar signal processing, and radar anti-jamming.

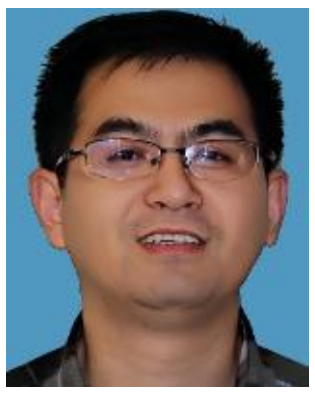

**Qinglong Bao** received his B.E and Ph.D degrees from the National University of Defense Technology in 2003 and 2010, respectively. Currently, he is an Associate Professor with the School of Electronic Science, National University of Defense Technology.

His current research interests include radar data acquisition and signal processing.

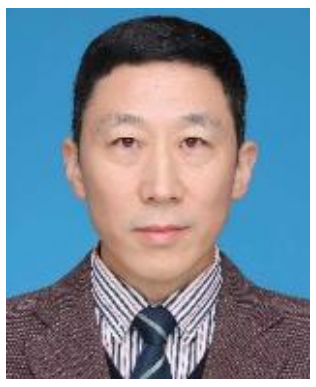

**Weidong Hu** was born in September 1967. He received the B.S. degree in microwave technology, the M.S. degree, and Ph.D. degree in communication and electronic system from the National University of Defense Technology, Changsha, China, in 1990, 1994, and 1997, respectively.

He is currently a Full Professor with the ATR Laboratory, National University of Defense Technology. His research interests include radar signal and data processing.